\documentclass[aps,prd,reprint,superscriptaddress,nofootinbib,floatfix,longbibliography]{revtex4-2}

\usepackage{graphicx}
\usepackage{amssymb,amsmath, amsfonts}
\usepackage{adjustbox}
\usepackage{xcolor}
\usepackage{hyperref}

\usepackage{booktabs}

\usepackage{lmodern}

\usepackage{microtype}
\begin{document}

\title{How the red-noise model affects the significance of gamma-ray quasi-periodic oscillations in blazars}

\author{Sikandar Akbar}
\email{darprince46@gmail.com}
\affiliation{Department of Physics, University of Kashmir,  Srinagar-190006, India}

\author{Zahir Shah}
\email{zahir.shah@manipal.edu}
\affiliation{Manipal Centre for Natural Sciences, Manipal Academy of Higher Education, Manipal, Karnataka 576104, India}

\author{Zahoor Malik}
\affiliation{Department of Physics, University of the Free State, Bloemfontein 9301, South Africa}

\begin{abstract}
The significance of year-scale quasi-periodic oscillations (QPOs) in \textit{Fermi} Large Area Telescope (LAT) blazar light curves is known to depend on the assumed red-noise model, usually a power law fitted to the same light curve. We measure how often this fails in simulated 18-yr light curves without a signal. When the true power spectrum bends from slope 0 to 2 at 1 or 3~yr, the power-law null gives a false $3\sigma$ period in 27 or 16\% of cases (nominal 0.27). Quoting the least significant power-law slope still gives 1.4 to 4.8\%. A bending null, calibrated with a double parametric bootstrap and averaged over the allowed spectral shapes, lowers this to at most 0.5\% (0.8 with other random seeds). At the sampling of real light curves it still gives up to 1.6\% for power-law noise of index 1 to 1.5, so we calibrate PG~1553+113 a second time. It can also absorb a real signal, so we also refit the spectrum without the candidate band. The 2.12-yr period of PG~1553+113 reaches 2.3 to 3.0$\sigma$ (fixed photon index) and 1.8 to 2.4$\sigma$ (free index) under the bending null; only the lower values keep the false-alarm rate nominal. The 2.18-yr period published in 2015 correlates with the later data at 2.1 to 2.3$\sigma$ (one-sided). For the non-blazar AGN PKS~0521$-$36 no period exceeds 2.6$\sigma$. In 65 LAT blazars the power-law null finds 12 periods at $2\sigma$ (1.7 to 6.8 expected) and the bending null finds 1 (2.2 to 6.4 expected). None is a detection.
\end{abstract}

\keywords{galaxies: active - BL Lacertae objects: general - BL Lacertae objects: individual: PG\,1553+113 - gamma-rays: galaxies - methods: statistical - methods: data analysis}
\maketitle

\section{Introduction}

Periodic modulation of blazar gamma-ray emission on year timescales, usually reported as quasi-periodic oscillations (QPOs), has been proposed for a few dozen sources, with PG~1553+113 the best-known case \citep{Ackermann2015,Abdollahi2024}. A periodic signal would point to processes such as a binary supermassive black hole or jet precession. The difficulty is that blazar variability is red noise. Red noise has more power on long timescales, so it produces peaks in any periodogram. The 18-yr record of the \textit{Fermi} Large Area Telescope (LAT) holds only six to nine cycles of a 2 to 3~yr period, and a few chance peaks will look periodic \citep{Vaughan2005,Vaughan2016,Covino2019}.

The standard response is to compute significance from light curves simulated with the same power spectral density (PSD) as the data \citep{Timmer1995,Emmanoulopoulos2013}. In most searches the PSD is taken to be a single power law \citep[e.g.][]{Penil2025c,Yang2026}, fitted to the light curve that is then searched. This raises two questions. Is a single power law the right shape? And does fitting the null to the same data change the significance? On the first, the evidence is mixed. Several studies find breaks in LAT PSDs at a few hundred days to a year \citep{Ryan2019,Tarnopolski2020}. \citet{Burd2021} describe the monthly light curves of 236 bright sources with an Ornstein--Uhlenbeck process, whose PSD in general bends from flat to a slope of 2. In contrast, single power laws describe the PSDs of 3C~279 and PKS~1510$-$089 from radio to gamma rays \citep{Goyal2022}.

It is already known that the significance of a QPO depends on the noise model. In other fields, \citet{Vaughan2010} compared power-law and bending power-law continua for X-ray AGN with posterior-predictive p-values, and noted that a bend close to a candidate frequency has a large effect on its significance. \citet{Inglis2015} showed for solar flares, and \citet{Xu2024} argued for X-ray AGN, that a poorly chosen background produces false detections. For LAT blazars, \citet{AitBenkhali2020} found that the local significance of candidate periods ranges from about 2.6 to more than $5\sigma$ across the allowed power-law slopes. \citet{Yang2026} quote the least significant value over a grid of slopes, and \citet{Penil2026b} report candidate significances under power-law, bending power-law, ARIMA and ARFIMA nulls. Simulation studies of how flares \citep{Penil2025a} and gaps \citep{Penil2025b} distort LAT periodicity searches generate the test light curves and the significance simulations from the same noise model.

One question is still open for LAT light curves: how often does a fitted null give a false detection when its spectral shape is wrong? Answering this is the first aim of this paper.

We ask three questions. How often does a wrong noise model give a false alarm? Can a fitted bend hide a real signal? Do published periods predict later data? For the first, we compare nine null procedures and a reference null with the noise model known on the same simulations. One of them is a double parametric bootstrap \citep{Beran1988,Davison1997} that calibrates the p-value for the PSD fit step. The double bootstrap is a standard method; what is new is that we apply it to a fitted bending null and test it when the spectral shape is wrong. For the second, we inject signals, and give a check that helps to show when a fitted bend has absorbed one. Third, we test published periods on later data and give the probability that red noise alone would match the prediction. Earlier studies compared the predicted and observed times of maxima, for PKS~2131$-$021 in the radio \citep{ONeill2022,Kiehlmann2025} and for PG~1553+113 in gamma rays \citep{Penil2026a,Penil2026b}. We then apply the procedure to PG~1553+113, to the non-blazar AGN PKS~0521$-$36, and to 65 LAT blazars, with null simulations that reproduce the flux distribution. Section~\ref{sec:setup} describes the simulations and the null procedures. Section~\ref{sec:results} gives false-alarm rates and detection power. Section~\ref{sec:data} gives the application to real data. Section~\ref{sec:discussion} discusses what a QPO claim should report. The appendices give the code checks, the tests with lognormal fluxes and other details.

\section{Simulation set-up}\label{sec:setup}

\subsection{Light curves and noise models}

Each light curve has 235 bins of 28~d (18~yr), evenly sampled, with no gaps, and is standardized to zero mean and unit variance. Noise is generated with the method of \citet{Timmer1995}, from a PSD
\begin{equation}
P(f) \propto \frac{f^{-a_{\rm low}}}{1 + (f/f_{\rm b})^{a_{\rm high}-a_{\rm low}}},
\end{equation}
with $f_{\rm b}$ the bend frequency. Equal slopes give a single power law. Each curve is simulated eight times longer than needed and the central segment is kept, so red-noise leakage is present. We label a power law (PL) of index $\beta$ as ``PL $\beta$'' and a bending power law (BPL) as, for example, ``BPL 0$\to$2, bend 1~yr'' (low-frequency slope 0, high-frequency slope 2, bend at a period of 1~yr). Twelve noise models are used (Table~\ref{tab:far}): three power laws, seven bending shapes including two that do not lie on the fitting grid (bends at 0.3 and 1.7~yr), one with lognormal fluxes (the exponential of 0.7 times a standardized Gaussian light curve, standardized again), and one with 30\% of the variance in white noise. In this last case the white noise is added to the test light curves and to the null with the noise model known, but not to the fitted nulls. The real light curves have 30-d bins. Repeating the main test with 222 bins of 30~d gives similar rates for the bending nulls; the power-law nulls vary more between runs (Appendix~\ref{app:diag}).

The simulations above, except one, have Gaussian fluxes, whereas blazar fluxes are closer to lognormal. To test the effect of this, we also generated light curves with the method of \citet{Emmanoulopoulos2013} (E13), which imposes a lognormal flux distribution of width $\sigma_{\ln F}=0.5$ or 1.0 and, approximately, the PSD. Four shapes were used: PL~1, PL~2, and BPL 0$\to$2 with bends at 1 and 3~yr. These light curves were tested with null simulations made with Timmer \& K\"onig noise and, separately, with E13 noise of the same width (Appendix~\ref{app:e13}). Each part of the code was checked separately (Appendix~\ref{app:validation}).

\subsection{Period search and test statistic}

The search uses the Lomb--Scargle periodogram \citep{Lomb1976,Scargle1982} over 166 trial frequencies, $f=(3+0.2j)/D$ with $j=0,1,2,\dots$ for a light curve of length $D$, up to 2 per yr, that is, periods of 0.5 to 6~yr and at least three cycles (168 frequencies for the 222-bin real light curves). The test statistic is
\begin{equation}
T = \max_j \frac{P_j}{\mu_j},
\end{equation}
where $P_j$ is the Lomb--Scargle power at trial frequency $j$ and $\mu_j$ is the mean power of the null simulations at that frequency. The p-value of $T$ is $(k+1)/(B+1)$, where $k$ of the $B$ null simulations have a $T$ at least as large as the observed one, so it is corrected for the number of trial periods. We quote $3\sigma$ as $p<0.0027$ (two-sided Gaussian convention) and use the false-alarm rate at that threshold as the main measure.

\subsection{Null procedures}\label{sec:nulls}

The PSD of each light curve is fitted on a grid of 151 shapes: 31 power laws with index 0 to 3, and 120 bending power laws with $a_{\rm low}\in\{0,0.5,1,1.5\}$, $a_{\rm high}\in\{1.5,2,2.5,3\}$ ($a_{\rm high}-a_{\rm low}\ge0.5$) and bend periods of 0.25, 0.5, 1, 2, 3, 5, 10 and 30~yr. The fit uses the fast Fourier transform (FFT) periodogram $I_i$ at the $n$ Fourier frequencies, without the zero and Nyquist frequencies; the Lomb--Scargle periodogram is used only for the search. For each shape the model is the mean FFT periodogram $S_i$ of its simulations, as in forward-modeling methods such as PSRESP \citep{Uttley2002}, and the fit maximizes the Whittle likelihood \citep{Whittle1953}
\begin{equation}
\ln L = -\sum_{i=1}^{n}\left[\ln(\hat{A}S_i)+\frac{I_i}{\hat{A}S_i}\right],\qquad \hat{A}=\frac{1}{n}\sum_{i=1}^{n}\frac{I_i}{S_i}.
\end{equation}
The normalization $\hat{A}$ is fitted separately for each shape. Because the model periodograms come from simulations, they already include red-noise leakage.

For each shape we store a set of simulated light curves, which we call the null bank, and use them to compute the p-values. The plug-in p-value is the p-value computed with the null fixed at one shape, without calibration. We compare ten procedures, nine fitted nulls and one reference. The first part of each name gives the null (PL, power law; BPL, bending power law). The second part says how the p-value is obtained: ``reg'' and ``fit'', from the best-fitting shape; ``cal'', the same after calibration; ``env'' and ``sup'', the largest p-value over a set of shapes; ``marg'' and ``avg'', averages over shapes.
\begin{description}
\item[PL-reg] power law, index from log-periodogram regression \citep{Vaughan2005}, best fit only;
\item[PL-fit] power law, Whittle fit, best fit only;
\item[PL-cal] PL-fit with the p-value calibrated for the fit step (below);
\item[PL-env] the largest plug-in p-value over the 31 power laws of the grid (slopes 0 to 3), similar to the envelope quoted by \citet{Yang2026} over slopes 0 to 4; extending our grid to slope 4 changes none of its false-alarm rates (computed for the simulations of Section~\ref{sec:results} only);
\item[BPL-fit] bending power law (power laws included), best fit only;
\item[BPL-marg] null simulations drawn from the shapes with a normalized likelihood weight above 0.001, in proportion to that weight, in the spirit of posterior-predictive p-values \citep{Vaughan2010}; here the null is averaged over shapes, while BPL-avg averages calibrated p-values;
\item[BPL-cal] BPL-fit calibrated at the best-fitting shape;
\item[BPL-avg] (recommended) the BPL-fit p-value is calibrated separately for each allowed shape, and the calibrated values are averaged with likelihood weights; at the real sampling it also needs the end-to-end check of Section~\ref{sec:pipefar};
\item[BPL-sup] the largest calibrated p-value among the allowed shapes (similar in spirit to \citet{Berger1994}, but without their coverage guarantee);
\item[Known] null simulated from the true noise model (reference).
\end{description}
Fitting the null to the same data biases the p-value, so we calibrate it with simulations, a double parametric bootstrap \citep{Beran1988,Davison1997}. (1) Choose a noise shape and simulate many light curves from it. (2) Fit and test each one exactly as the real light curve, and record its best-fit p-value. (3) The calibrated p-value is the fraction of these p-values that are as small as, or smaller than, the observed one. Because the shapes lie on a grid, this distribution is computed once per shape (6000 simulations each). We call a shape ``allowed'' if it fits the light curve almost as well as the best one, that is, if its log-likelihood is within 8 of the maximum. Limits of 2 and 4 give similar rates (Appendix~\ref{app:diag}). Every grid shape has the same prior weight, so the 120 bending shapes carry most of it; equal weights for the two families change BPL-avg little (Appendix~\ref{app:diag}). In Sections~\ref{sec:setup} and \ref{sec:results} the null bank has 3000 simulations per shape, and each noise model is tested with 6000 light curves.

\section{Results}\label{sec:results}

\subsection{False-alarm rates}

\begin{figure*}
\centering
\includegraphics[width=1.0\textwidth]{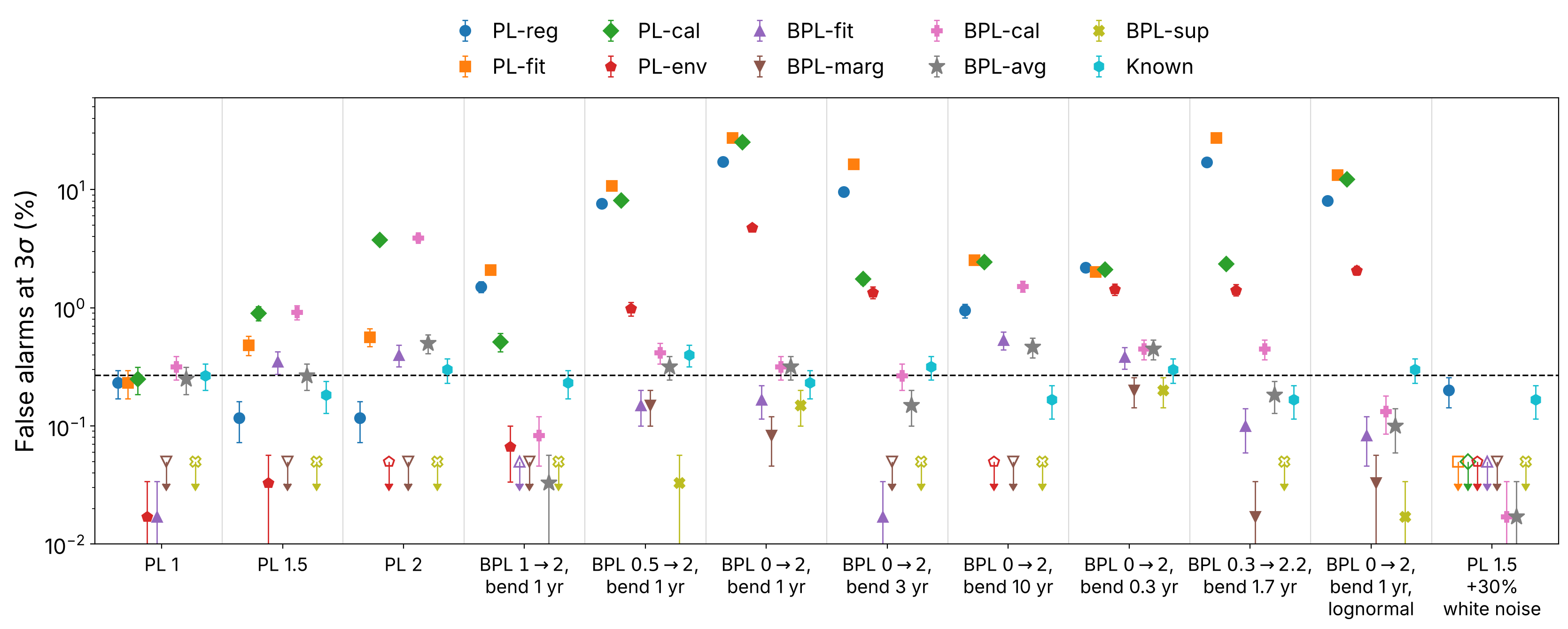}
\caption{False-alarm rates at trials-corrected $3\sigma$ (Table~\ref{tab:far}), log scale. Horizontal axis: true noise model; symbols: null procedure (Section~\ref{sec:nulls}); error bars: binomial $1\sigma$. Dashed line: nominal 0.27\%. Open symbols with arrows: no false alarm, 95\% upper limit.}
\label{fig:far}
\end{figure*}

Table~\ref{tab:far} and Fig.~\ref{fig:far} give the fraction of pure-noise light curves with a trials-corrected $3\sigma$ period. In short, the power-law null works when the noise is a power law of index up to about 1.5, and fails when the PSD bends inside the searched range.

\begin{table*}
\centering
\caption{False-alarm rates (\%) at trials-corrected $3\sigma$ for simulated light curves with no periodic signal, 6000 per row; nominal 0.27\%. The binomial error is about 0.07 percentage points at the nominal rate and 0.6 at 27\%; a printed 0.00 allows up to 0.05\% (95\%, one-sided). For PL-fit and PL-cal on bending noise the scatter between runs is larger (Appendix~\ref{app:diag}). Rows: true noise model (PL~$\beta$, power law of index $\beta$; BPL $a\to b$, bend $X$~yr, bending power law with slopes $a$ and $b$ either side of a bend at period $X$). Columns: null procedure used for the test (Section~\ref{sec:nulls}). Bold: more than three times nominal.}
\label{tab:far}
\footnotesize
\adjustbox{max width=\textwidth}{\begin{tabular}{lrrrrrrrrrr}
\toprule
True noise & PL-reg & PL-fit & PL-cal & PL-env & BPL-fit & BPL-marg & BPL-cal & \textbf{BPL-avg} & BPL-sup & Known \\
\midrule
PL 1 & 0.23 & 0.23 & 0.25 & 0.02 & 0.02 & 0.00 & 0.32 & 0.25 & 0.00 & 0.27 \\
PL 1.5 & 0.12 & 0.48 & \textbf{0.90} & 0.03 & 0.35 & 0.00 & \textbf{0.92} & 0.27 & 0.00 & 0.18 \\
PL 2 & 0.12 & 0.57 & \textbf{3.77} & 0.00 & 0.40 & 0.00 & \textbf{3.92} & 0.50 & 0.00 & 0.30 \\
BPL 1$\to$2, bend 1 yr & \textbf{1.50} & \textbf{2.10} & 0.52 & 0.07 & 0.00 & 0.00 & 0.08 & 0.03 & 0.00 & 0.23 \\
BPL 0.5$\to$2, bend 1 yr & \textbf{7.63} & \textbf{10.78} & \textbf{8.15} & \textbf{0.98} & 0.15 & 0.15 & 0.42 & 0.32 & 0.03 & 0.40 \\
BPL 0$\to$2, bend 1 yr & \textbf{17.13} & \textbf{27.47} & \textbf{25.25} & \textbf{4.77} & 0.17 & 0.08 & 0.32 & 0.32 & 0.15 & 0.23 \\
BPL 0$\to$2, bend 3 yr & \textbf{9.53} & \textbf{16.48} & \textbf{1.75} & \textbf{1.35} & 0.02 & 0.00 & 0.27 & 0.15 & 0.00 & 0.32 \\
BPL 0$\to$2, bend 10 yr & \textbf{0.95} & \textbf{2.53} & \textbf{2.45} & 0.00 & 0.53 & 0.00 & \textbf{1.52} & 0.47 & 0.00 & 0.17 \\
BPL 0$\to$2, bend 0.3 yr & \textbf{2.18} & \textbf{2.02} & \textbf{2.12} & \textbf{1.43} & 0.38 & 0.20 & 0.45 & 0.45 & 0.20 & 0.30 \\
BPL 0.3$\to$2.2, bend 1.7 yr & \textbf{17.03} & \textbf{27.47} & \textbf{2.35} & \textbf{1.42} & 0.10 & 0.02 & 0.45 & 0.18 & 0.00 & 0.17 \\
BPL 0$\to$2, bend 1 yr, lognormal & \textbf{8.02} & \textbf{13.27} & \textbf{12.20} & \textbf{2.07} & 0.08 & 0.03 & 0.13 & 0.10 & 0.02 & 0.30 \\
PL 1.5, +30\% white noise & 0.20 & 0.00 & 0.00 & 0.00 & 0.00 & 0.00 & 0.02 & 0.02 & 0.00 & 0.17 \\
\bottomrule
\end{tabular}}
\end{table*}

When the noise is a single power law of index 1 or 1.5, PL-reg and PL-fit are close to nominal (0.12 to 0.48\%). When the PSD bends, the power-law nulls fail. For a full bend (slope 0 to 2) at 1 or 3~yr, PL-fit gives 27.5 and 16.5\%, and BPL 0.3$\to$2.2, bend 1.7~yr, which is not on the grid, gives 27.5\%. The excess is largest when the bend lies inside the searched range and falls for bends at 0.3 or 10~yr. Calibrating the power-law null (PL-cal) does not repair it reliably: the rate stays at 25\% for a bend at 1~yr and falls to about 2\%, still well above nominal, for bends at 1.7 and 3~yr. The shape family is wrong, and a calibration of the fit step cannot change that. A lognormal flux distribution on top of a bend halves the PL-fit rate (13.3 against 27.5\%) but does not repair it. Taking the least significant power law over all slopes (PL-env) makes the power-law null cautious on power-law noise (0.00 to 0.03\%), but it does not repair it on bending noise. For bends with a slope change of 1.5 or more at 0.3 to 3~yr it gives 1.0 to 4.8\%, and 12 to 33\% at $2\sigma$ (nominal 4.55\%). An envelope over slopes allows for a wrong slope; it cannot allow for a wrong shape. The exact rates of PL-fit and PL-cal on bending noise should not be read too precisely: for BPL 0$\to$2, bend 3~yr, PL-cal ranges from 1.1 to 9.4\% between runs (Appendix~\ref{app:diag}). On pure red noise \citet{Penil2025b} found a rate of 0.21\%, similar to ours, in a test where the light curves and the null also share one noise model.

A bending null removes the large errors, but how the p-value is computed still matters. We consider the best fit (BPL-fit), the averaged null (BPL-marg) and the calibrated best fit (BPL-cal) in turn. BPL-fit is over-cautious for most shapes and reaches about twice nominal for steep or long-bend noise. BPL-marg gives no false alarms on power-law noise and at most 0.20\% on bending noise, which also means it misses real signals (Section~\ref{sec:power}). Calibrating at the best-fitting shape fails for steep noise: BPL-cal and PL-cal give 3.9 and 3.8\% for a power law of index 2. The calibration code is not the cause. Calibrated at the true shape instead of the fitted one, PL-cal gives 0.20\% and BPL-cal 0.18 to 0.35\% on power laws of index 1 to 2 (Appendix~\ref{app:diag}). The excess comes mainly from calibrating at the fitted shape instead of the true one. For index-2 noise, leakage makes indices between 2 and 3 look almost the same, so the fitted index is often too steep. A steeper fitted index gives a smaller plug-in p-value (rank correlation $-0.39$), and calibrating at that same steep index makes it smaller again. The result is too many false alarms. A wider grid (indices to 4) makes this worse, and a tapered periodogram for the fit repairs index-2 noise but raises the rates for a bend at 3~yr, so neither is a fix.

Since the problem comes from relying on a single fitted shape, we average the calibration over all allowed shapes (BPL-avg). This reduces the excess of false alarms for steep noise but does not remove it. In the main run BPL-avg gives 0.02 to 0.50\%. For index-2 noise it gives 0.50\% in the main run and 0.55 to 0.82\% in the five variants of Appendix~\ref{app:stability}, about two to three times nominal. The depth of the allowed set (2, 4 or 8 in log-likelihood) and equal weights for the power-law and bending families change these rates little (Appendix~\ref{app:diag}). At the $2\sigma$ level BPL-avg gives 10.4\% for index-2 noise against a nominal 4.55\%, so weak claims on steep red noise remain unreliable with any of these methods.

Does the flux distribution matter? To check this, we repeated the test on E13 light curves with lognormal fluxes (Appendix~\ref{app:e13}). The power-law null fails there as well (PL-fit 4.9 to 32.9\% on bending noise). BPL-avg stays at 0.08 to 0.38\% when its null simulations are also made with E13, but not when they are Gaussian: for index-2 noise it then gives 4.10 and 1.80\% at $\sigma_{\ln F}=0.5$ and 1.0. We therefore use E13 simulations for all significances quoted for the real data (Section~\ref{sec:data}).

\subsection{Detection power}\label{sec:power}

\begin{figure*}
\centering
\includegraphics[width=0.9\textwidth]{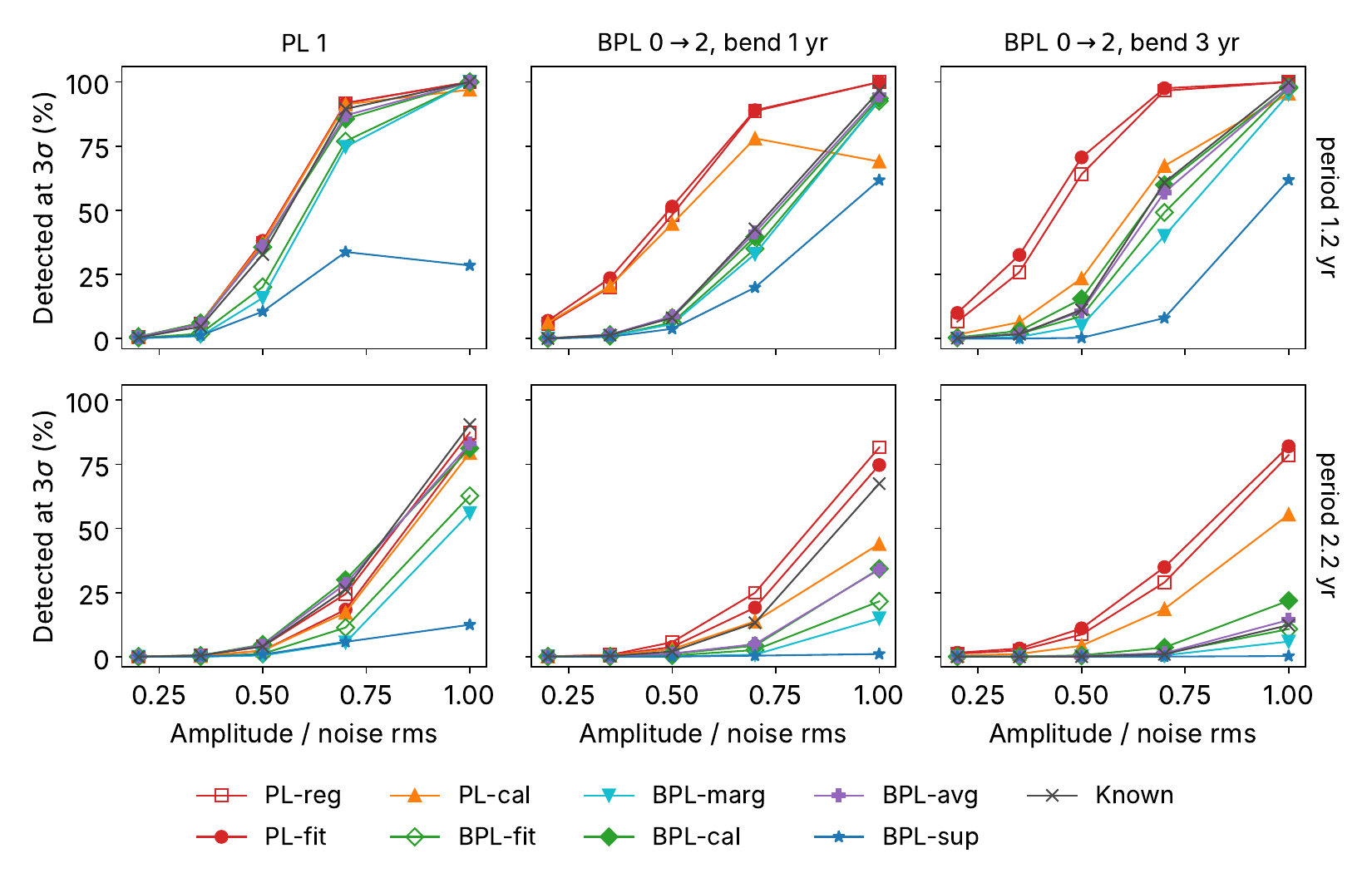}
\caption{Detection rate at trials-corrected $3\sigma$, with the period recovered within 15\%, against the amplitude of an injected sinusoid in units of the noise rms; 2000 simulated light curves per point. Columns: true noise model; rows: injected period (1.2 or 2.2~yr). Lines: null procedures (Section~\ref{sec:nulls}); PL-env is not shown. Table~\ref{tab:power} gives selected values, and those of PL-env. At amplitude 1.0 almost all plug-in p-values sit at the smallest value the null bank can give ($1/3001$), and BPL-sup then depends on the largest few simulations of one bank: for PL~1 and 1.2~yr a repeat with another seed gives 56 and 99\% at amplitudes 0.7 and 1.0, instead of 34 and 28. The BPL-sup curves are therefore not reliable at the largest amplitudes; BPL-avg changes by at most 2 points there. The fall of PL-cal for BPL 0$\to$2, bend 1~yr and 1.2~yr probably has the same cause, which we did not test.}
\label{fig:power}
\end{figure*}

We added a sinusoid of period 1.2 or 2.2~yr with random phase, its peak amplitude given in units of the root-mean-square (rms) amplitude of the noise. A detection is a $3\sigma$ result with the recovered period within 15\% of the injected one (2000 light curves per case). Fig.~\ref{fig:power} shows the results; the numbers are in Table~\ref{tab:power} (Appendix~\ref{app:power}).

On power-law noise, BPL-avg is close to the known-noise reference (36 against 33\% at amplitude 0.5 and period 1.2~yr; 83 against 90\% at amplitude 1.0 and 2.2~yr), while BPL-fit finds 20\% in the first case. These are detection rates at the same nominal threshold, not at the same true false-alarm rate. PL-env loses power for the longer period: on power-law noise it finds a 2.2-yr signal of amplitude 0.7 in 13\% of light curves, against 28\% for BPL-avg. On bending noise the power-law nulls find more signals, but they also find many periods that are not there, so these detections cannot be trusted. The weak point of the fitted bending nulls is a 2.2-yr signal in noise that bends at 1~yr, which puts the signal on the flat side of the bend: at amplitude 1.0, BPL-avg finds 34\% where the reference finds 67\%. With the bend at 3~yr there is no loss (14 against 12\%). A signal near a fitted bend, the case met in PG~1553+113, is tested in Section~\ref{sec:pg1553}.

Even when the noise is known, sensitivity is limited. A 2.2-yr sinusoid with an amplitude equal to the noise rms is found in 67\% of 18-yr light curves if the noise (BPL 0$\to$2) bends at 1~yr, but in only 12\% if it bends at 3~yr. At half the noise rms it is found in at most 2\% in both cases.

\subsection{Stability}

To check that these results do not depend on our particular set-up, we repeated the false-alarm test with two other random seeds, a 12-yr baseline, simulations 32 times longer than the light curve, and 7-d bins (Appendix~\ref{app:stability}). The power-law null fails in every variant, most strongly with 7-d bins (51 to 90\% for PL-fit on the three strong bends). With 28-d bins BPL-avg stays within twice nominal for 10 to 12 of the 12 noise models in each variant and never exceeds 1.05\%; with 7-d bins it reaches 2.55\%.

\section{Application to Fermi-LAT light curves}\label{sec:data}

\subsection{Data and extensions to the method}\label{sec:lcdata}

We used monthly (30-d) light curves from the \textit{Fermi}-LAT Light Curve Repository \citep{Abdollahi2023}, 0.1 to 100~GeV, August 2008 to October 2026 (downloaded in November 2026), in both the fixed-index and free-index versions, and analyzed both photon flux and its logarithm. Real light curves differ from those of Section~\ref{sec:setup} in four ways, and we added each of them to the simulations. (i) Flux distribution: every simulated light curve is made with the E13 method, with the PSD shape being tested and a lognormal flux distribution of width $\sigma_{\ln F}^2=\mathrm{var}(\ln F)-\langle(\sigma_F/F)^2\rangle$, the variance of $\ln F$ less the mean squared fractional error; for ln flux this distribution is Gaussian. A light curve for which this difference is not positive has no measurable intrinsic variability in $\ln F$ and cannot be analyzed with E13 simulations. (ii) Gaps: every simulated light curve copies the real gaps. For the PSD fit only, missing bins are filled by linear interpolation, identically in data and simulations. (iii) Measurement noise: per-bin Gaussian noise with the reported errors is added to every simulation, with the red-noise part carrying the remaining variance. We call the fraction of variance from measurement errors the white-noise share. (iv) Upper limits are treated as missing bins (1 or 2 of 222 bins for PKS~0521$-$36, none for PG~1553+113). We used 50\,000 (PG~1553+113) and 20\,000 (PKS~0521$-$36) simulations per shape. Tables~\ref{tab:pg} and \ref{tab:pks} also give the flux results with Gaussian simulations; Section~\ref{sec:discussion} compares the two generators.

\subsection{False alarms of the full pipeline}\label{sec:pipefar}

The false-alarm rates of Section~\ref{sec:results} hold for evenly sampled light curves without measurement errors. Real data have gaps and errors, so we measured the rates again with the full pipeline used for the real light curves. For each of the two sources we built the null bank and the calibration with the same procedure as for the real light curve: its time grid, missing bins, per-bin errors, white-noise share and E13 flux distribution. The null bank has 20\,000 (PG~1553+113) and 4000 (PKS~0521$-$36) simulations per shape, against 50\,000 and 20\,000 in the analysis of the real light curves, and the calibration 8000. We then analyzed 4000 noise light curves per noise model, drawn with the same sampling, errors and flux distribution but without a signal. The width of the flux distribution, the white-noise share and the errors are fixed at their measured values in these light curves, so the noise in estimating them is not included. Table~\ref{tab:pipefar} gives the rates.

\begin{table*}
\centering
\caption{False-alarm rates (\%) at trials-corrected $3\sigma$ of the full real-data pipeline (E13 simulations, fixed-index flux only), 4000 noise light curves per row; nominal 0.27\%, binomial error about 0.08 percentage points at the nominal rate. All light curves of a row share one null bank, which adds scatter that is not counted in this error. Rows: true noise model. Columns: null procedure (Section~\ref{sec:nulls}), with the sampling, errors, white-noise share and flux distribution of PG~1553+113 (15\% white noise; null bank of 20\,000 per shape) or PKS~0521$-$36 (3\%; 4000 per shape). Known: plug-in p-value at the true shape, not available for the off-grid shape or for the smaller PKS~0521$-$36 run. Bold: more than three times nominal.}
\label{tab:pipefar}
\footnotesize
\adjustbox{max width=\textwidth}{\begin{tabular}{lrrrrrrrrr}
\toprule
 & \multicolumn{5}{c}{PG~1553+113 sampling} & \multicolumn{4}{c}{PKS~0521$-$36 sampling} \\
True noise & PL-fit & PL-cal & \textbf{BPL-avg} & BPL-sup & Known & PL-fit & PL-cal & \textbf{BPL-avg} & BPL-sup \\
\midrule
PL 1 & \textbf{1.18} & \textbf{2.10} & \textbf{1.62} & 0.17 & 0.33 & 0.25 & 0.28 & 0.23 & 0.03 \\
PL 1.5 & 0.15 & \textbf{1.12} & 0.80 & 0.00 & 0.20 & 0.47 & \textbf{1.77} & 0.70 & 0.03 \\
PL 2 & 0.12 & 0.47 & 0.35 & 0.00 & 0.28 & 0.20 & 0.60 & 0.23 & 0.00 \\
BPL 0$\to$2, bend 1~yr & \textbf{6.78} & \textbf{1.73} & 0.35 & 0.10 & 0.30 & \textbf{14.90} & \textbf{6.42} & 0.42 & 0.20 \\
BPL 0$\to$2, bend 3~yr & \textbf{2.65} & \textbf{1.73} & 0.25 & 0.00 & 0.33 & \textbf{8.95} & \textbf{3.12} & 0.25 & 0.05 \\
BPL 0.5$\to$2, bend 3~yr & 0.80 & 0.62 & 0.20 & 0.03 & 0.40 & \textbf{3.33} & \textbf{1.50} & 0.28 & 0.07 \\
BPL 0.3$\to$2.2, bend 1.7~yr & \textbf{3.38} & \textbf{1.85} & 0.23 & 0.03 & -- & \textbf{12.03} & \textbf{3.92} & 0.15 & 0.00 \\
\bottomrule
\end{tabular}}
\end{table*}

With the sampling of PKS~0521$-$36 BPL-avg gives 0.15 to 0.70\%. With that of PG~1553+113 it is close to nominal for bending noise (0.20 to 0.35\%) but gives 1.6 and 0.8\% for power laws of index 1 and 1.5, three to six times nominal; PL-cal gives 2.1 and 1.1\%. With the true shape as the null the rates are nominal for the shapes on the grid (0.20 to 0.40\%), so the excess appears only when the shape has to be fitted. The next test shows which ingredient of the data triggers it.

We removed one ingredient at a time (Table~\ref{tab:ablate}, 16\,000 light curves per row). For PL~1 the excess needs the white noise: without it, BPL-avg falls from 1.71 to 0.18\%. For PL~1.5 either the white noise or the E13 generator is enough: the rate is 0.71\% without white noise, and falls to 0.16\% only when both are removed. Unequal errors and the missing bin have no clear effect. In these runs the white noise is in both the test light curves and the null. A likely reason is that both ingredients add power at high frequencies relative to the red-noise shape (Appendix~\ref{app:validation}), which we did not test further. For PL~2 they act the other way: with both, PL-cal gives 0.44\%, and without them 5.6\%. The white-noise row of Table~\ref{tab:far} is a different case: there the white noise is added to the test light curves but not to the null, and BPL-avg stays at 0.02\%.

With both samplings PL-fit gives too many false alarms on bending noise: 2.7 to 15\% in Table~\ref{tab:pipefar}, except for one case at 0.8\%. BPL-sup stays at or below 0.2\% throughout. At $2\sigma$ (nominal 4.55\%) BPL-avg gives 4.0 to 9.4\% with the sampling of PG~1553+113 and 3.4 to 9.8\% with that of PKS~0521$-$36, and PL-fit gives 2.6 to 10.5\% on power-law noise with either sampling. These ranges include power laws of index 1.2 and 1.4, which are not in Table~\ref{tab:pipefar}, and the larger bank for PKS~0521$-$36 described below. For PG~1553+113 these slopes are close to the best power laws of the fits in Section~\ref{sec:pg1553}, and BPL-avg gives 9.4 and 8.6\% for them at $2\sigma$ (8.8 and 8.9\% in a run with 16\,000 light curves).

The size of the null bank also matters. With only 4000 simulations per shape, the $3\sigma$ threshold itself is uncertain: with the true shape as the null and the sampling of PG~1553+113, a bank of 4000 gave 0.68\% on PL~1, against 0.33\% with 20\,000. The PKS~0521$-$36 rates of Table~\ref{tab:pipefar} use a bank of 4000. We repeated them with a bank of 20\,000, as in the analysis of the real light curve, and new random numbers. BPL-avg then gives 0.10 to 0.20\% for the four bending shapes of Table~\ref{tab:pipefar}, and 0.18, 0.88, 1.55, 1.03 and 0.45\% for power laws of index 1, 1.2, 1.4, 1.5 and 2. The excess for index 1.2 to 1.5, three to six times nominal, therefore also occurs with this sampling, where the white-noise share is only 3\% and the flux distribution is wider. The best power law of PKS~0521$-$36 has index 0.8 to 0.9, and no period in it is significant (Section~\ref{sec:pks}), so we did not calibrate this source a second time.

In real data, upper limits occur when the source is faint, so the missing bins are not random. Our simulations, however, always remove the same bins, whatever the simulated flux. We tested whether this affects the false-alarm rate with light curves that have the error--flux relation of PKS~0521$-$36 and 10\% missing bins, removed either at random or as the bins of lowest signal-to-noise ratio. Each light curve was analyzed with a null that copies its own gaps (2000 light curves per case, two noise shapes). Removing the faint bins lowers the rates: at $2\sigma$, BPL-avg gives 1.7 against 4.1\% for PL~1, and 1.7 against 5.5\% for BPL 0$\to$2, bend 3~yr; at $3\sigma$ both modes give 0.05 to 0.15\%. PL-fit on the bending noise falls from 6.2 to 2.0\% at $3\sigma$. In this test, with 10\% upper limits and the errors of PKS~0521$-$36, copying the gaps is conservative.

\subsection{Out-of-sample test of a published period}

The significance from a period search depends on the null and on the number of periods tried. A period that is already published allows a more direct test: does it predict the data taken afterwards? We fix the period at the published value, fit only the phase to bins that end before the last date of the data used in the publication, and compute the Pearson correlation $r$ between the predicted cycle and the bins that start after that date. The repository times are bin centres; the bin that contains the cutoff is used in neither part. The period is not searched, so there is no look-elsewhere effect in period. The noise weights, however, use the whole light curve, including the later part. The null distribution of $r$ is built by running the same steps on E13 light curves (with the real gaps and measurement noise) for each of the 151 shapes; the shapes are weighted by their fit to the whole light curve. We report $p$ for the best power law, the likelihood-weighted average over allowed shapes, and the largest $p$ in that set. Since a positive $r$ is the prediction, we quote one-sided significances. They are not directly comparable with the search values, which are two-sided: $2.1\sigma$ one-sided and $2.4\sigma$ two-sided are the same p-value.

Earlier checks of this kind compared predicted and observed peak times within a fixed tolerance \citep{Kiehlmann2025,Penil2026a,Penil2026b}. Red noise passes such a check often. With the tolerance of $\pm0.2$ of a period used by \citet{Penil2026b}, and with the observed peak taken over the full cycle, which is our rule and not stated in their paper, a single prediction passes in 28 to 41\% of light curves without periodicity. For their 59 predictions, 17 to 24 passes would then be expected from noise alone, against their 19 (Appendix~\ref{app:tolerance}). Predictions for the same source are not independent, so the scatter around this expectation is larger than binomial. The correlation test gives a null distribution directly.

\subsection{PG 1553+113}\label{sec:pg1553}

\begin{figure*}
\centering
\includegraphics[width=0.9\textwidth]{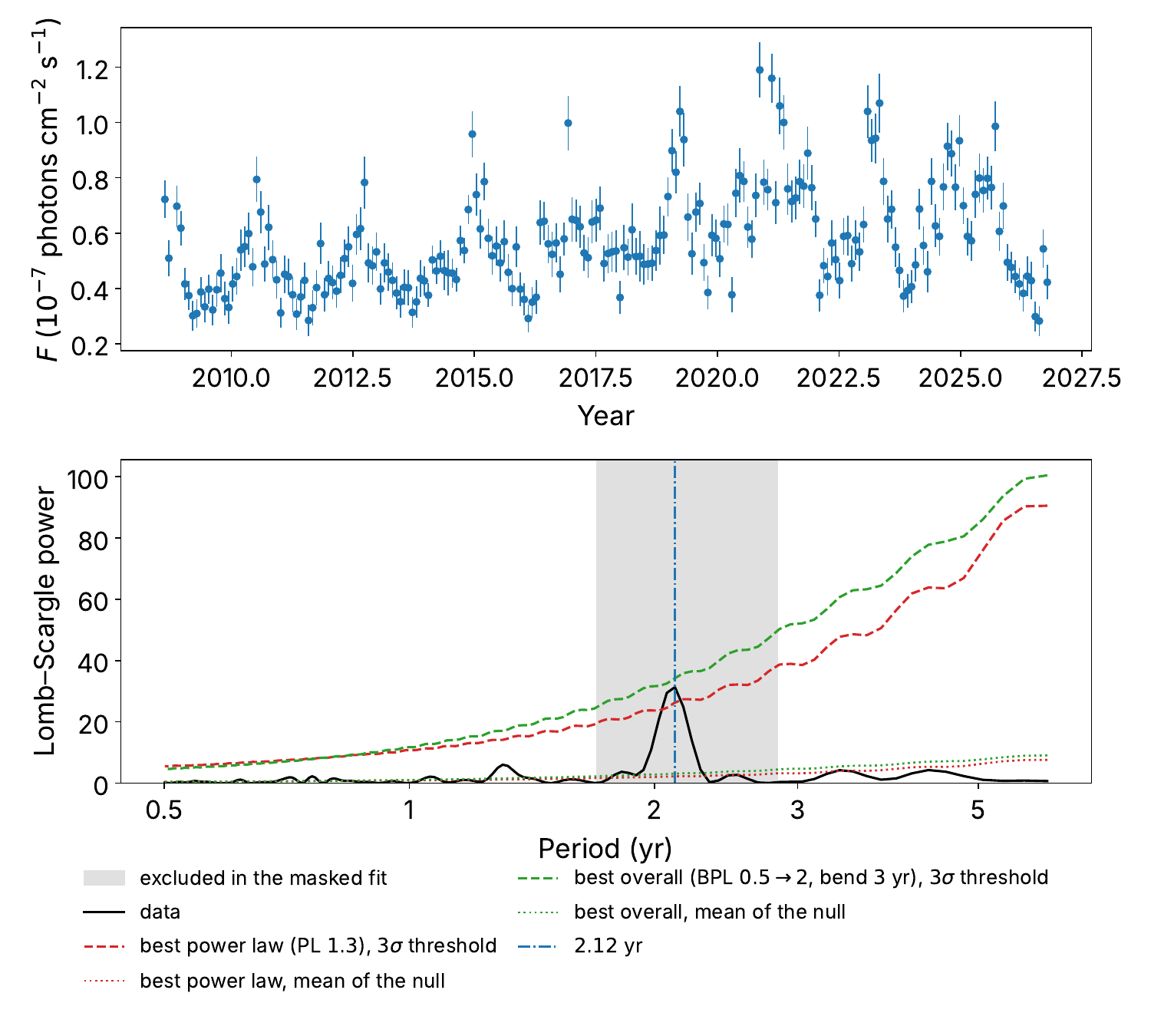}
\caption{PG~1553+113, fixed-index flux. Top: monthly LAT light curve. Bottom: Lomb--Scargle periodogram (black), with the mean power of the E13 null simulations (dotted) and the plug-in global $3\sigma$ threshold (dashed) for the best power law (red) and the best overall shape (green). Vertical line: the 2.12-yr peak; shaded: the band excluded in the masked fit (1.70 to 2.83~yr). The peak is above the power-law threshold and below the bending one.}
\label{fig:pg}
\end{figure*}

The light curve has 221 of 222 bins (October 2008 has no entry in the repository), all with a likelihood test statistic (TS) above 90. The white-noise share is 15\% in the fixed-index flux light curve and 23\% in the free-index one. Table~\ref{tab:pg} gives the search results and Fig.~\ref{fig:pg} the light curve and periodogram.

\subsubsection*{Period search}

\begin{table*}
\centering
\caption{PG~1553+113 period search. Rows: version of the light curve (fixed- or free-index photon flux, analyzed in flux or ln flux) and type of null simulation (E13 or Gaussian). Columns: white-noise share, the fraction of variance from measurement errors; period of the most significant peak; PL-fit to BPL-sup, its two-sided trials-corrected significance ($\sigma$) under each null; best PSD, the best-fitting shape; $\Delta\ln L$, its log-likelihood gain over the best power law. 50\,000 simulations per shape. These values are before the second calibration (Table~\ref{tab:pgcal}). The period is that of BPL-avg; for the fixed-index flux with E13 simulations the PL-fit and PL-cal period is 2.07~yr.}
\label{tab:pg}
\footnotesize
\adjustbox{max width=\textwidth}{\begin{tabular}{lrrrrrrrlr}
\toprule
Light curve & White-noise share (\%) & Period (yr) & PL-fit & PL-cal & BPL-fit & \textbf{BPL-avg} & BPL-sup & Best PSD & $\Delta\ln L$ \\
\midrule
\multicolumn{10}{l}{\textit{E13 simulations}} \\
fixed index, flux & 15 & 2.12 & 3.46 & 3.21 & 2.72 & 2.96 & 2.39 & BPL 0.5$\to$2, bend 3 yr & 1.5 \\
fixed index, ln flux & 19 & 2.12 & 3.69 & 3.60 & 2.62 & 2.98 & 2.36 & BPL 0.5$\to$2.5, bend 2 yr & 3.5 \\
free index, flux & 23 & 2.12 & 2.75 & 2.59 & 2.00 & 2.19 & 1.92 & BPL 0.5$\to$2, bend 3 yr & 1.0 \\
free index, ln flux & 27 & 2.12 & 2.89 & 2.77 & 1.70 & 1.88 & 1.65 & BPL 0.5$\to$3, bend 1 yr & 2.6 \\
\multicolumn{10}{l}{\textit{Gaussian simulations (comparison)}} \\
fixed index, flux & 15 & 2.12 & 3.69 & 3.94 & 2.75 & 2.98 & 2.42 & BPL 0.5$\to$2, bend 3 yr & 1.4 \\
free index, flux & 23 & 2.12 & 2.86 & 2.80 & 2.01 & 2.18 & 1.89 & BPL 0.5$\to$2, bend 3 yr & 0.9 \\
\bottomrule
\end{tabular}}
\end{table*}

The highest raw periodogram peak is at 2.12~yr in all four versions (the largest $T$ under PL-fit is at 2.07~yr for the fixed-index flux). Its significance depends on the null: 2.8 to 3.7$\sigma$ with PL-fit, 2.6 to 3.6$\sigma$ with PL-cal and 1.9 to 3.0$\sigma$ with BPL-avg.

\subsubsection*{Does the bend come from the peak?}

In three of the four versions the best overall fit places a bend at 2 to 3~yr, close to the candidate period (Table~\ref{tab:pg}). The position of the bend is uncertain: with a new set of simulations it moves from 3 to 0.5~yr for the free-index flux (Table~\ref{tab:pgmask}). To test whether the bend is caused by the peak, we refitted the PSD with the four Fourier frequencies inside 1.70 to 2.83~yr (periods 1.82 to 2.60~yr) excluded; the six lower frequencies (3.0 to 18~yr) are kept (Table~\ref{tab:pgmask}). The fit to the data and its null distribution both use E13 simulations; the null distribution was also computed with Gaussian ones (Appendix~\ref{app:diag}).

\begin{table}
\centering
\caption{PG~1553+113: best-fitting PSD shape and $\Delta\ln L$, its log-likelihood gain over the best power law, fitted to all frequencies (columns 2--3) and with the band 1.70--2.83~yr around the 2.12-yr peak excluded (columns 4--5). Rows: version of the light curve. E13 simulations, 3000 per shape, independent of those of Table~\ref{tab:pg}, so best shapes can differ between neighboring grid cells.}
\label{tab:pgmask}
\footnotesize
\adjustbox{max width=\columnwidth}{\begin{tabular}{llrlr}
\toprule
Light curve & Best shape, all & $\Delta\ln L$ & Best shape, band excluded & $\Delta\ln L$ \\
\midrule
fixed index, flux & BPL 0.5$\to$2, bend 3 yr & 1.38 & PL 1 & 0.00 \\
fixed index, ln flux & BPL 0.5$\to$2.5, bend 2 yr & 3.40 & BPL 1$\to$1.5, bend 1 yr & 0.37 \\
free index, flux & BPL 1$\to$2.5, bend 0.5 yr & 0.95 & BPL 1$\to$1.5, bend 1 yr & 0.06 \\
free index, ln flux & BPL 0.5$\to$2.5, bend 1 yr & 2.48 & BPL 1$\to$2.5, bend 0.25 yr & 0.78 \\
\bottomrule
\end{tabular}}
\end{table}

With the band excluded, the gain of a bend falls from 1.38 to 0 for the fixed-index flux, where the best fit is a power law of index 1, and from between 0.95 and 3.40 to between 0.06 and 0.78 in the other three versions, where a weak or short bend (0.25 to 1~yr) remains. No version keeps a bend at 2 to 3~yr. The best power law has index 1.3 with all frequencies and 1.0 to 1.2 with the band excluded, so the peak also steepens the power-law fit. But would the same happen if the bend were real? Removing four frequencies could also hide a true bend at 2 to 3~yr. To check this, we applied the masked fit to pure noise with the sampling of PG~1553+113 (4000 light curves per shape, Appendix~\ref{app:diag}). With the flux distribution and white-noise share of PG~1553+113, the masked fit prefers a power law in at most 12\% of light curves when the noise has a strong bend at 2 or 3~yr (slope change of at least 1.5), in 16\% when the bend is weak (1$\to$2 at 2~yr), and in 34 to 56\% when the noise is a power law. For the shape that the full fit of the fixed-index flux prefers (BPL 0.5$\to$2, bend 3~yr) the fraction is 5\%. For strong bends the gain with the band excluded is at most 0.6 in 3 to 24\% of light curves, and in 43\% for BPL 1$\to$2.5, bend 3~yr. In noise, the four frequencies carry little of the bend: removing them lowers the median $\Delta\ln L$ by at most 0.90. Table~\ref{tab:masknull} gives the values, also for Gaussian noise. The masked fit therefore favors a power law or a weak bend. Excluding the candidate band removes most of the evidence for a bend, so the bend in the full fit probably comes from the peak. The band was chosen after seeing the peak, so this test is not blind. \citet{Vaughan2010} saw a similar effect of a bend near a candidate QPO in the X-ray AGN RE~J1034+396.

The test above used noise only. We then asked the opposite question: if a real signal is present, does the full fit mistake it for a bend, and does the masked fit reveal this (Table~\ref{tab:inject})? We added a 2.12-yr sinusoid of peak amplitude 0.5 to 0.9 times the noise rms to power-law noise of index 1 to 1.5, with the set-up of PG~1553+113 (E13, 15\% white noise); the sinusoid fitted to the data has 0.75 to 0.89, which is probably an overestimate. The full fit then puts a bend at 2 or 3~yr in 26 to 93\% of light curves, against 10 to 16\% without the signal, so a bending null does absorb such a signal. When the bend has absorbed a signal, the masked best fit is a power law in only 23 to 37\% of light curves. Seeing a power law therefore argues against a strong real bend, but not seeing one does not rule out a signal. The drop in $\Delta\ln L$ is a better sign. In PG~1553+113 the gain is at least 1 with all frequencies and at most 0.6 with the band excluded for both fixed-index versions. The free-index versions just miss these limits (0.95 and 0.06 for the flux, 2.48 and 0.78 for ln flux). The limits were chosen after seeing the data. Such a pattern ($\Delta\ln L\ge1$ and $\le0.6$) occurs in 12 to 64\% of light curves with the signal, in 0.1 to 2\% of pure power-law noise, in 1 to 6\% of noise with a strong bend at 2 to 3~yr, and in about 4\% of noise with a weak bend (1$\to$2 at 2~yr) or a long one (0$\to$1.5 at 10~yr). These are chances of seeing the pattern under each model, not the chance that the signal is real.

\subsubsection*{Second calibration}

The significances in Table~\ref{tab:pg} are correct only if the pipeline has its nominal false-alarm rate. Section~\ref{sec:pipefar} showed that, for power-law noise with the sampling and errors of PG~1553+113, the rate is higher than nominal. The values in Table~\ref{tab:pg} may therefore be too high, and we calibrated them a second time. For a given noise shape, the calibrated p-value is the fraction of noise light curves, analyzed with the full pipeline, that give a p-value at least as small as the observed one; we then convert it to $\sigma$. We averaged these p-values with the likelihood weights of the shapes within 8 in log-likelihood of the best fit to the data, and as a bound we also give the largest of them (Table~\ref{tab:pgcal}). This rule was fixed before the values were computed, but the need for the step became clear only after we had seen the pipeline false-alarm rates. The observed and the noise light curves are analyzed with the same null bank (20\,000 per shape). In the fixed-index light curve, the 2.12-yr peak reaches 2.8 and 3.0$\sigma$ under BPL-avg after weighting (flux and ln flux), and 2.3 and 2.4$\sigma$ for the most cautious allowed shape. The free-index versions give 2.4 and 2.1$\sigma$, and 2.1 and 1.9$\sigma$.

The weighted values may be too high. The weights favor shapes with a bend at 2 to 3~yr, but the masked fit suggests that this bend comes from the peak itself. For power-law noise of index 1.0 to 1.5, close to the best power laws of the full and masked fits (1.0 to 1.3), the significance is lower: BPL-avg gives 2.3 to 2.6$\sigma$ (fixed index) and 1.9 to 2.2$\sigma$ (free index; 1.8 to 1.9$\sigma$ for the flux in the repeat described below). Under the same noise PL-fit gives 2.9 to 3.5$\sigma$ (fixed index) and 2.5 to 2.8$\sigma$ (free index); the values marked in Table~\ref{tab:pgcal} rest on fewer than 10 noise light curves. The PL-fit values are the highest, but they rest on a null chosen after the masked fit, so we do not adopt them as the result.

The result depends on the simulations of the null bank. A repeat of the whole calculation with new random numbers gives 2.8$\sigma$ (weighted) and 2.3$\sigma$ (most cautious) for the fixed-index flux, as before, but 2.0 and 1.8$\sigma$ for the free-index flux, instead of 2.4 and 2.1$\sigma$. If the observed p-values of Table~\ref{tab:pg}, from the larger bank of 50\,000, are calibrated against the noise light curves of Table~\ref{tab:pgcal}, the weighted values are 2.9 and 3.0$\sigma$ (fixed index) and 2.1 and 1.9$\sigma$ (free index). The free-index values change because the best-fitting shape changes from one bank to the other. We therefore quote 1.8 to 2.4$\sigma$ for the free index.

 We also measured the false-alarm rate of the complete two-step procedure, with new random numbers, on independent noise light curves with the set-up of the fixed- and free-index flux (4000 per noise shape). At $3\sigma$ the weighted value gives 0.1 to 0.5\% for bending noise and for index 2, but still 0.5 to 1.2\% for power laws of index 1 to 1.5, two to four times nominal. Before the second calibration the same light curves give 0.5 to 1.6\%. The weighted second calibration therefore removes only part of the excess. The value for the most cautious allowed shape gives at most 0.23\% at $3\sigma$ and at most 4.2\% at $2\sigma$ for every noise shape tested. It is the only one of the two that keeps the false-alarm rate at or below nominal, so the lower ends of our ranges are the safer values.

\begin{table*}
\centering
\caption{PG~1553+113: significance ($\sigma$, two-sided) of the observed p-value after calibrating the full pipeline. The observed and the noise light curves are analyzed with the same null bank (20\,000 per shape), so the observed p-values differ slightly from those of Table~\ref{tab:pg}. Rows: noise shape used to simulate the noise light curves (power laws around the masked fit; BPL 0.5$\to$2, bend 3~yr, the best fit in Table~\ref{tab:pg}; and BPL 0$\to$1.5, bend 10~yr, a weak long bend). The last two rows combine noise shapes and are sensitivity estimates, not significances for one noise model: the likelihood-weighted average over all shapes within 8 in log-likelihood of the best fit to the data (99 to 124 shapes), and the largest p-value among them. Columns: version of the light curve (fixed or free photon index; flux or ln flux), and the procedure whose observed p-value is calibrated, BPL-avg or PL-fit. Each p-value is the fraction of 8000 noise light curves with a p-value at least as small as the observed one. An asterisk marks values based on fewer than 10 such light curves (between 3 and 7); these are approximate.}
\label{tab:pgcal}
\footnotesize
\adjustbox{max width=\textwidth}{\begin{tabular}{lrrrrrrrr}
\toprule
 & \multicolumn{2}{c}{fixed, flux} & \multicolumn{2}{c}{free, flux} & \multicolumn{2}{c}{fixed, ln flux} & \multicolumn{2}{c}{free, ln flux} \\
Noise shape & BPL-avg & PL-fit & BPL-avg & PL-fit & BPL-avg & PL-fit & BPL-avg & PL-fit \\
\midrule
PL 1 & 2.33 & 2.91 & 2.10 & 2.49 & 2.42 & 3.33$^{*}$ & 1.91 & 2.58 \\
PL 1.2 & 2.34 & 3.02 & 2.07 & 2.52 & 2.50 & 3.33$^{*}$ & 1.89 & 2.70 \\
PL 1.4 & 2.51 & 3.33$^{*}$ & 2.12 & 2.67 & 2.54 & 3.37$^{*}$ & 1.91 & 2.78 \\
PL 1.5 & 2.59 & 3.29$^{*}$ & 2.16 & 2.77 & 2.61 & 3.48$^{*}$ & 1.96 & 2.84 \\
BPL 0.5$\to$2, bend 3~yr & 2.98 & 3.01 & 2.51 & 2.44 & 3.01 & 3.42$^{*}$ & 2.20 & 2.60 \\
BPL 0$\to$1.5, bend 10~yr & 2.77 & 3.11 & 2.38 & 2.53 & 2.90 & 3.33$^{*}$ & 2.03 & 2.65 \\
\midrule
Likelihood-weighted, allowed shapes & 2.82 & 2.99 & 2.37 & 2.40 & 2.97 & 3.08 & 2.14 & 2.33 \\
Most cautious allowed shape & 2.33 & 1.68 & 2.07 & 1.16 & 2.41 & 1.97 & 1.87 & 1.36 \\
\bottomrule
\end{tabular}}
\end{table*}

The fixed-index versions have a smaller share of measurement noise, which is a reason to prefer them. However, we did not make this choice before the analysis, and the free-index versions give lower significances, so we report both.

\subsubsection*{Test on later data}

\begin{figure*}
\centering
\includegraphics[width=0.8\textwidth]{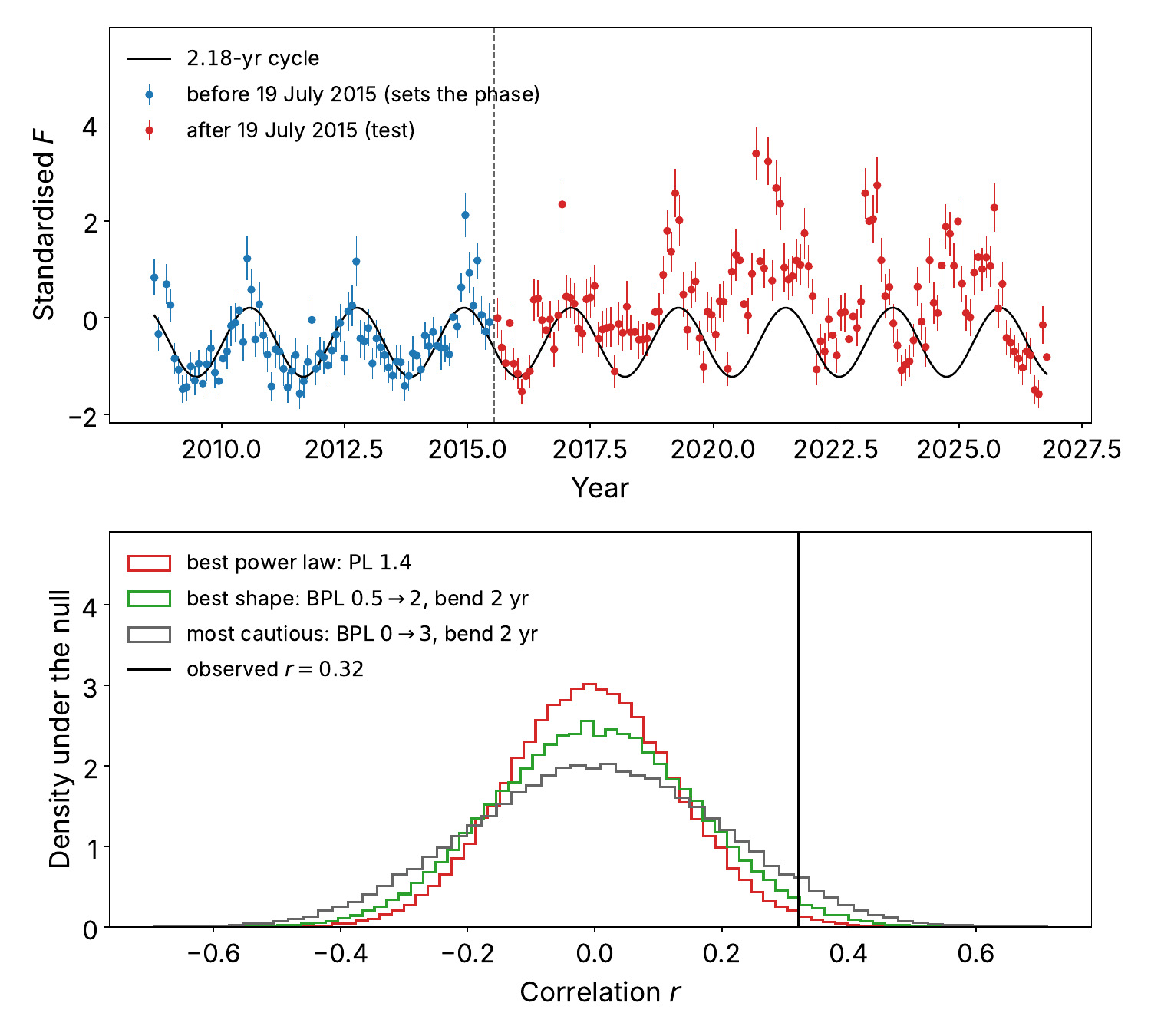}
\caption{PG~1553+113 out-of-sample test, fixed-index flux. Top: standardized light curve; blue, bins before 19 July 2015 used to fit the phase of the 2.18-yr cycle (black line); red, later bins used for the test. Bottom: distributions of the correlation $r$ under E13 nulls of the best power law, the best shape and the most cautious shape; vertical line, observed $r$. The likelihood-weighted average quoted in Table~\ref{tab:pgpred} is not drawn. The shapes are fitted with this test's own simulations and can differ from Table~\ref{tab:pg} between neighboring grid cells.}
\label{fig:pgpred}
\end{figure*}

For the out-of-sample test we used the period of \citet{Ackermann2015}, $2.18\pm0.08$~yr, found in data up to Modified Julian Date (MJD) 57222.65 (19 July 2015). We fixed the period at 2.18~yr and fitted the phase to the 83 of our 221 detected bins that end before that date. This predicts maxima at 2017.1, 2019.3, 2021.5, 2023.7 and 2025.8; the authors themselves predicted maxima in 2017 and 2019. Table~\ref{tab:pgpred} and Fig.~\ref{fig:pgpred} give the results for the 137 later bins (5.2 cycles).

\begin{table*}
\centering
\caption{PG~1553+113 out-of-sample test of the 2.18-yr period of \citet{Ackermann2015}: phase fitted to data before MJD 57222.65 (19 July 2015), correlation measured on later bins. The bin that contains the cutoff date is not used. Columns: test bins and cycles, the number of later bins and of periods they cover; $r$, Pearson correlation of prediction and data; last three columns, one-sided significance ($\sigma$) of $r$ under E13 nulls of the best power law, the likelihood-weighted average over the allowed shapes, and the allowed shape with the largest p-value (most cautious). Italic rows: ends of the published $\pm1\sigma$ range, chosen with hindsight and not part of the result; ``--'', negative $r$. Last row: first row with Gaussian simulations.}
\label{tab:pgpred}
\footnotesize
\adjustbox{max width=\textwidth}{\begin{tabular}{llrrrrrr}
\toprule
Period, light curve & Quantity & Test bins & Cycles & $r$ & Best power law & Average over allowed & Most cautious \\
\midrule
2.18~yr, fixed index & flux & 137 & 5.2 & 0.32 & 2.4 & 2.1 & 1.6 \\
2.18~yr, fixed index & ln flux & 137 & 5.2 & 0.34 & 2.6 & 2.1 & 1.8 \\
2.18~yr, free index & flux & 137 & 5.2 & 0.32 & 2.5 & 2.3 & 1.7 \\
2.18~yr, free index & ln flux & 137 & 5.2 & 0.35 & 2.6 & 2.3 & 1.9 \\
\textit{2.10~yr, fixed index (hindsight)} & flux & 137 & 5.4 & 0.58 & 4.1 & 3.9 & 3.4 \\
\textit{2.26~yr, fixed index (hindsight)} & flux & 137 & 5.0 & -0.12 & -- & -- & -- \\
2.18~yr, fixed index, Gaussian simulations & flux & 137 & 5.2 & 0.32 & 2.4 & 2.2 & 1.6 \\
\bottomrule
\end{tabular}}
\end{table*}

The correlation reaches 2.1 to 2.3$\sigma$ averaged over the allowed shapes, 2.4 to 2.6$\sigma$ under the best power law and 1.6 to 1.9$\sigma$ under the most cautious shape. The brightest bins of the five predicted cycles are at 2016.9, 2019.2, 2020.9, 2023.3 and 2025.7 (fixed-index flux), each earlier than predicted, as expected if the true period is nearer 2.1~yr. Within the published uncertainty the result changes from 3.9$\sigma$ at 2.10~yr to a weak negative correlation at 2.26~yr. The 2.10-yr value is chosen with hindsight and is not a result; it shows that the 2015 period was not precise enough to forecast a decade ahead. To allow for the uncertainty of the published period, we also averaged $r$ over periods from 2.02 to 2.34~yr ($\pm2\sigma$) with Gaussian weights, and treated the null simulations in the same way. This gives 2.3 to 2.4$\sigma$ averaged over the allowed shapes, 2.6 to 2.7$\sigma$ under the best power law and 1.8 to 1.9$\sigma$ under the most cautious shape (fixed-index flux and ln flux).

\subsubsection*{Comparison with earlier work}

Table~\ref{tab:compare} compares our values with earlier studies. The quoted significances are not all of the same kind: some are corrected for the range of periods searched, as ours are, and some are not. Under a power-law null the results are similar. Our values are lower under a bending null. This differs from \citet{Penil2026b}, who found similar or slightly higher values for this source under a bending null, with the bending form of \citet{Chakraborty2020}. A likely reason is that our best fit puts the bend close to the candidate period in three of the four versions (Table~\ref{tab:pg}). The same study reports that the three maxima predicted from its 12-yr analysis fall within its tolerance window. \citet{Yang2026} removed the faint bins and used E13 simulations. Their least significant value over slopes 0 to 4, $2.7\sigma$, is inside our calibrated range of 2.3 to 3.0$\sigma$ for the fixed-index light curve. On simulated light curves our similar envelope (slopes 0 to 3; the rates are the same for 0 to 4) is cautious for power-law noise but not for bending noise (PL-env in Table~\ref{tab:far}), so such an envelope is not a bound if the PSD bends.

\begin{table*}
\centering
\caption{PG~1553+113: significance of the 2.1 to 2.2-yr period in this and earlier work. Columns: study; data span and bins; method (LS, Lomb--Scargle; SSA, singular spectrum analysis); noise model of the null; what the significance is corrected for (periods, the range of periods searched; sources, the number of sources searched); significance, two-sided where we converted it from a p-value.}
\label{tab:compare}
\footnotesize
\adjustbox{max width=\textwidth}{\begin{tabular}{llllll}
\toprule
Study & Data & Method & Null & Corrected for & Significance ($\sigma$) \\
\midrule
\citet{Penil2025b} & 12 yr, 28 d & LS; SSA & power law + Poisson noise & no & 3.6; 4.0 to 4.4 \\
\citet{Abdollahi2024} & 15 yr, 20 and 45 d & LS & E13, PSD of the data & periods$^{a}$ & about 4 (1.5 to $>4$)$^{b}$ \\
\citet{Rico2025} & 12 yr, 28 d & SSA + LS & power law & periods & about 4 \\
 & & & & periods, 494 sources & about 2.2 \\
\citet{Penil2026b} & 17 yr, 30 d & LS & power law & no & 3.5 to 3.7 \\
 & & & bending power law & no & 4.0 to 4.2 \\
 & & several & several & periods, 1492 sources & about 0 \\
\citet{Yang2026} & to Feb.\ 2023, monthly & FFT & power law, reference slope & periods & 3.4 ($p=7\times10^{-4}$) \\
 & & & least significant slope & periods & 2.7 ($p=7.5\times10^{-3}$) \\
 & & & least significant slope & periods, 41 sources & $p\approx0.31$ \\
This work, PL-fit & 18 yr, 30 d & LS & power law & periods & 2.8 to 3.7 \\
This work, BPL-avg & 18 yr, 30 d & LS & bending power law & periods, second calibration & 1.8 to 3.0 \\
\bottomrule
\end{tabular}}

\raggedright\footnotesize $^{a}$ They compare with the highest peak of each simulated periodogram; we take this as a correction for periods. $^{b}$ Range over their flux types, bin sizes and detrending.
\end{table*}

We chose PG~1553+113 because a period had already been claimed. The data behind that claim (83 of our 221 bins) are also part of our search, so the search significance is not independent of the claim. The out-of-sample test is much less affected, because its period was fixed with data before July 2015. It is not fully free of selection: a later study with more data had already reported the same modulation \citep{Abdollahi2024} when we chose the source. Over their samples, \citet{Penil2026b} find a local significance of 3.7$\sigma$ for PG~1553+113 and about 0$\sigma$ after correcting for the number of trials, and \citet{Dinesh2026} find a false-alarm probability of 4.7\% after correcting for 97 blazars. Our values do not include that correction (Section~\ref{sec:discussion}).

\subsection{PKS 0521$-$36}\label{sec:pks}

\begin{figure*}
\centering
\includegraphics[width=0.7\textwidth]{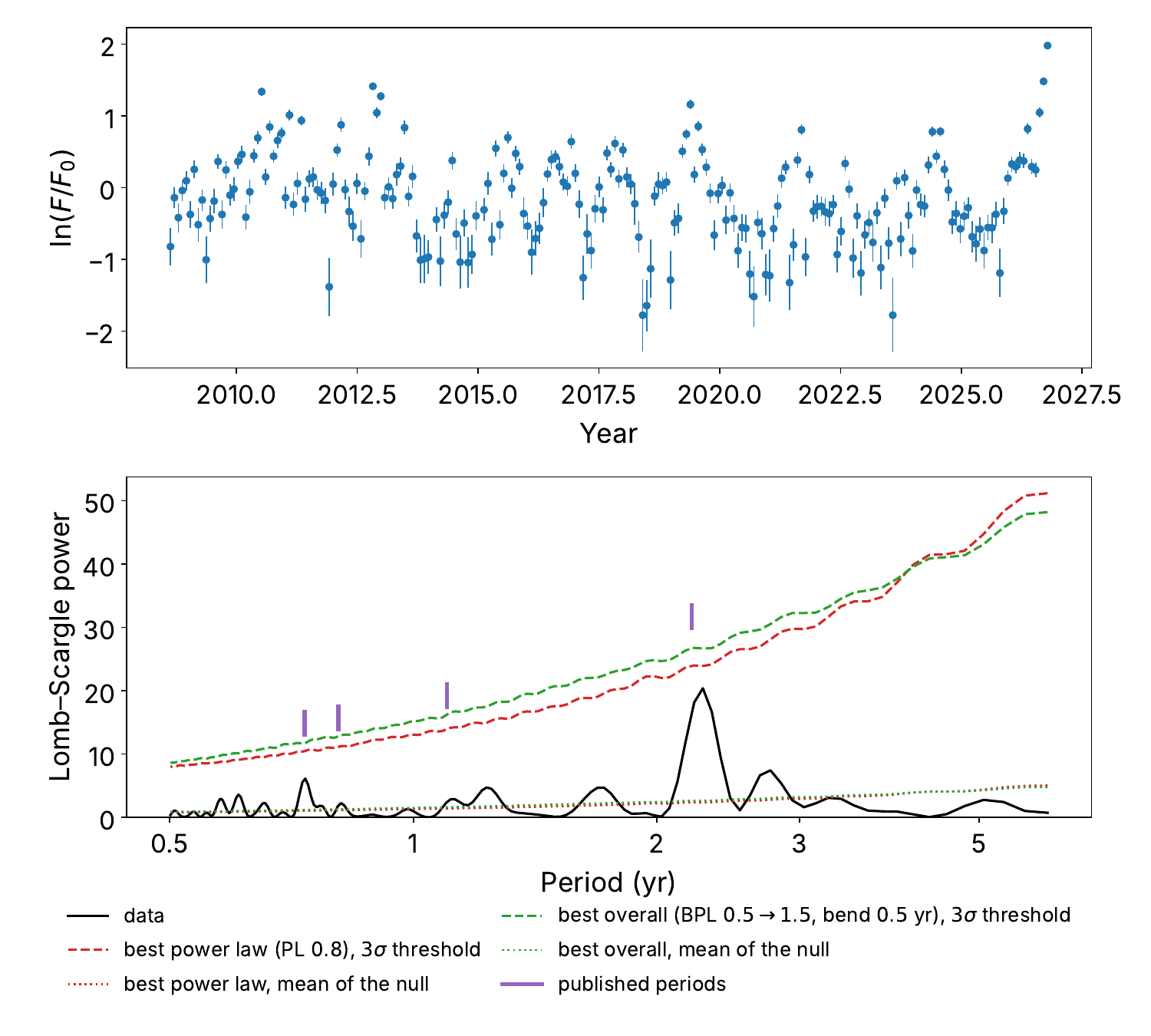}
\caption{PKS~0521$-$36, fixed-index ln flux. Top: monthly LAT light curve, $\ln(F/F_0)$ with $F_0=10^{-7}$ photons cm$^{-2}$ s$^{-1}$. Bottom: Lomb--Scargle periodogram (black), with the mean power of the E13 null simulations (dotted) and the plug-in global $3\sigma$ threshold (dashed) for the best power law (red) and the best overall shape (green). Vertical ticks: the four published periods. The 2.28-yr peak is below both thresholds.}
\label{fig:pks}
\end{figure*}

PKS~0521$-$36 is not a blazar; both papers below describe it as a non-blazar AGN. It has had two claims with different periods: a 1.1-yr QPO at about $5\sigma$ in a 5.8-yr segment between two outbursts \citep[MJD 56317 to 58447;][]{Zhang2021}, and periods of 268, 295 and 806~d (0.73, 0.81 and 2.21~yr) in a later analysis of 15~yr of data \citep{Sharma2023}. The two papers used different time ranges, so the claims do not contradict each other. Table~\ref{tab:pks} gives our search results and Fig.~\ref{fig:pks} the light curve.

\begin{table*}
\centering
\caption{PKS~0521$-$36 period search. Rows: version of the light curve (fixed- or free-index photon flux, analyzed in flux or ln flux) and type of null simulation (E13 or Gaussian). Columns: white-noise share, the fraction of variance from measurement errors; period of the most significant peak under the power-law nulls and under the bending nulls; PL-fit to BPL-sup, its two-sided trials-corrected significance ($\sigma$) under each null; best PSD, the best-fitting shape; $\Delta\ln L$, its log-likelihood gain over the best power law. Upper-limit bins treated as missing (2 fixed-index, 1 free-index). 20\,000 simulations per shape.}
\label{tab:pks}
\footnotesize
\adjustbox{max width=\textwidth}{\begin{tabular}{lrrrrrrrrlr}
\toprule
Light curve & White-noise share (\%) & Period, PL (yr) & Period, BPL (yr) & PL-fit & PL-cal & BPL-fit & \textbf{BPL-avg} & BPL-sup & Best PSD & $\Delta\ln L$ \\
\midrule
\multicolumn{11}{l}{\textit{E13 simulations}} \\
fixed index, flux & 3 & 0.74 & 2.28 & 1.93 & 1.91 & 1.89 & 2.05 & 1.87 & BPL 0.5$\to$1.5, bend 0.25 yr & 0.1 \\
fixed index, ln flux & 9 & 2.28 & 2.28 & 2.45 & 2.40 & 2.18 & 2.29 & 1.98 & BPL 0.5$\to$1.5, bend 0.5 yr & 0.2 \\
free index, flux & 5 & 0.73 & 2.28 & 2.22 & 2.20 & 2.11 & 2.25 & 1.91 & BPL 0.5$\to$1.5, bend 0.25 yr & 0.4 \\
free index, ln flux & 15 & 2.28 & 2.28 & 2.55 & 2.28 & 2.51 & 2.56 & 2.26 & BPL 0.5$\to$1.5, bend 0.5 yr & 0.1 \\
\multicolumn{11}{l}{\textit{Gaussian simulations (comparison)}} \\
fixed index, flux & 3 & 2.28 & 2.28 & 1.92 & 1.92 & 1.72 & 1.86 & 1.73 & BPL 0.5$\to$1.5, bend 0.25 yr & 0.1 \\
free index, flux & 5 & 0.73 & 2.28 & 2.10 & 2.09 & 2.01 & 2.16 & 1.78 & BPL 0.5$\to$1.5, bend 0.25 yr & 0.6 \\
\bottomrule
\end{tabular}}
\end{table*}

Under the bending nulls the most significant peak is at 2.28~yr in all versions; under the power-law nulls it is at 0.73 to 0.74~yr, the 268-d (0.73-yr) period of \citet{Sharma2023}, or at 2.28~yr. Every E13 value lies between 1.9 and 2.6$\sigma$. The best power law has index 0.8 to 0.9 (E13; 0.7 for the fixed-index flux with Gaussian simulations), and a bend improves the log-likelihood by at most 0.4 (E13), so the choice of null hardly changes the significance, although it changes which period is the most significant. There is no peak at 1.1~yr in the 18-yr periodogram. Table~\ref{tab:pkspred} tests each published period on the data after its paper.

\begin{table*}
\centering
\caption{PKS~0521$-$36 out-of-sample tests of four published periods, fixed-index light curve. Phase fitted to data before each paper's cutoff: 29 March 2021 (MJD 59302) for the 1.1-yr claim; 31 August 2023 (MJD 60187) for the others. The bin that contains the cutoff is not used. Periods tested: 1.1~yr (401.8~d; \citet{Zhang2021} give $411\pm33$~d with the Lomb--Scargle periodogram), 268, 295 and 806~d. Columns: test bins and cycles, the number of later bins and of periods they cover; $r$, Pearson correlation of prediction and data; last three columns, one-sided significance ($\sigma$) under E13 nulls of the best power law, the likelihood-weighted average over the allowed shapes, and the most cautious allowed shape.}
\label{tab:pkspred}
\footnotesize
\adjustbox{max width=\textwidth}{\begin{tabular}{llrrrrrr}
\toprule
Claim & Quantity & Test bins & Cycles & $r$ & Best power law & Average over allowed & Most cautious \\
\midrule
1.1~yr \citep{Zhang2021} & flux & 68 & 5.1 & 0.19 & 1.3 & 1.2 & 1.1 \\
1.1~yr \citep{Zhang2021} & ln flux & 68 & 5.1 & 0.13 & 0.9 & 0.8 & 0.7 \\
268~d \citep{Sharma2023} & flux & 38 & 4.3 & 0.29 & 1.6 & 1.5 & 1.4 \\
268~d \citep{Sharma2023} & ln flux & 38 & 4.3 & 0.21 & 1.2 & 1.1 & 0.9 \\
295~d \citep{Sharma2023} & flux & 38 & 3.9 & 0.17 & 0.9 & 0.9 & 0.8 \\
295~d \citep{Sharma2023} & ln flux & 38 & 3.9 & 0.15 & 0.8 & 0.8 & 0.6 \\
806~d \citep{Sharma2023} & flux & 38 & 1.4 & 0.11 & 0.4 & 0.4 & 0.3 \\
806~d \citep{Sharma2023} & ln flux & 38 & 1.4 & 0.39 & 1.3 & 1.3 & 0.9 \\
\bottomrule
\end{tabular}}
\end{table*}

None of the four periods is confirmed. The best case, 268~d in flux, reaches 1.5 to 1.6$\sigma$, which is not unusual for the best of four tests (probability about 21\% if they were independent). The test has little power here, though. To see whether the test could have confirmed a real period, we added each published period to simulated noise, with the amplitude fitted to the data before the claim, and repeated the test (Table~\ref{tab:pkspower}). The observed correlations lie within the range expected if the fitted sinusoid were real: an $r$ at or below the observed value would occur with probability 0.37 to 0.59 in ln flux, and 0.14 to 0.89 in flux, the lowest for the 806-d period. The highest flux value, for 1.1~yr, means little, because the fitted amplitude is only 0.03 of the residual rms, so there is practically no prediction to test. The later data therefore neither confirm nor rule out the published periods. \citet{Zhang2021} claimed the 1.1-yr period only for the segment between the outbursts, while we fitted the phase to all bins before the cutoff. With the phase fitted to the 68 bins of that segment alone, $r$ stays the same (0.19 in flux and 0.13 in ln flux). A signal that lived only in that segment is not excluded by our tests. The 806-d (2.21-yr) period is close to our 2.28-yr peak and is probably the same feature; it has completed only 1.4 cycles since the end of the data used for it. The light curve ends in the brightest flare of the mission (October 2026), which dominates the variance of the last segment in flux; the ln-flux results are the more reliable.

\subsection{A sample of LAT blazars}\label{sec:sample}

To see how the choice of null acts on a population, we ran the same search (E13 simulations, fixed-index flux) on a sample of blazars. We selected 150 blazars by their hard photons. Of these, 68 passed the data cuts and 65 could be analyzed with E13 simulations. The 150 are the 27 flat-spectrum radio quasars of the fourth catalog of hard \textit{Fermi}-LAT sources \citep[4FHL;][]{Acero2026_4FHL} that have a Light Curve Repository light curve; 16 further Compton-dominated blazars with photons above 100\,GeV from \citet{Naseef2026}; and 111 4FHL BL Lac objects: those with a light curve and 100 or more photons expected above 20\,GeV from their 4FHL spectra, together with the 21 examined by \citet{2026ApJS..282...35A}, which are included in the 111. Four sources are in two of these lists. The repository itself lists only variable sources (variability index above 21.67). We made no further selection on variability or on earlier QPO claims. We used the monthly light curves and kept those with at most 10\% upper limits and at least 120 detected bins. The 65 light curves are of 12 flat-spectrum radio quasars, 51 BL Lac objects and 2 blazars of other types. The 3 others that passed the cuts have no measurable intrinsic variability: measurement errors give 88 to 97\% of the variance in flux, and in $\ln F$ they exceed the observed variance, so $\sigma_{\ln F}^2$ is negative and E13 is undefined (Section~\ref{sec:lcdata}). This stage used 4000 bank and 8000 calibration simulations per shape. A bank of this size adds its own Monte Carlo error at $3\sigma$ (Section~\ref{sec:pipefar}), so every source with $p<0.01$ under any null in any of the three runs of Table~\ref{tab:sample} was repeated with 10\,000 and 50\,000 (Table~\ref{tab:sample2}).

\begin{table*}
\centering
\caption{Blazar sample, first run: number of light curves with a trials-corrected period at $2\sigma$ / $3\sigma$. Rows: type of null simulation (E13 or Gaussian) and quantity searched. Analyzed: number of light curves, with the numbers expected by chance at $2\sigma$ / $3\sigma$ in brackets. Other columns: null procedure (Section~\ref{sec:nulls}). Gaussian: Timmer \& K\"onig simulations. The Gaussian flux run includes three light curves without measurable intrinsic variability (Section~\ref{sec:sample}), which the other two runs do not analyze. 4000 null and 8000 calibration simulations per shape. With the repeated values of Table~\ref{tab:sample2} for five sources, the E13 row changes to 1 / 0 for BPL-avg and 2 / 1 for BPL-cal.}
\label{tab:sample}
\footnotesize
\adjustbox{max width=\textwidth}{\begin{tabular}{lrrrrrrr}
\toprule
Simulations, quantity & Analyzed (chance) & PL-fit & PL-cal & BPL-fit & BPL-cal & \textbf{BPL-avg} & BPL-sup \\
\midrule
E13, flux & 65 (3.0 / 0.18) & 12 / 2 & 6 / 1 & 1 / 0 & 2 / 0 & 1 / 1 & 1 / 0 \\
Gaussian, flux & 68 (3.1 / 0.18) & 10 / 2 & 6 / 0 & 1 / 0 & 2 / 0 & 2 / 0 & 1 / 0 \\
Gaussian, ln flux & 65 (3.0 / 0.18) & 10 / 2 & 4 / 2 & 2 / 0 & 2 / 0 & 2 / 0 & 2 / 0 \\
\bottomrule
\end{tabular}}
\end{table*}

With 65 light curves, 3.0 periods at $2\sigma$ and 0.18 at $3\sigma$ are expected by chance. The power-law null (PL-fit) finds 12 light curves with a period at $2\sigma$, four times the chance number, and 2 of these reach $3\sigma$. At the real sampling PL-fit already gives 2.6 to 10.5\% at $2\sigma$ on pure power-law noise (Section~\ref{sec:pipefar}), or 1.7 to 6.8 light curves, so 12 is still about two to seven times too many. The calibrated bending null (BPL-avg) finds one source, PG~1553+113. Taking all the noise shapes tested in Section~\ref{sec:pipefar}, 2.2 to 6.4 would be expected. PG~1553+113 reaches $3\sigma$ in the first run but falls just below $3\sigma$ when repeated with more simulations. These ranges use the sampling of two sources. In the sample the white-noise share has a median of 9\%; for the 27 light curves with 15\% or more, the rates found with the sampling of PG~1553+113 are the relevant ones.

A bending shape gives a higher likelihood than a power law for 53 of the 65 light curves (82\%), more than the 34 to 66\% found for power-law noise with the sampling of our two sources. How many of these bends are real? For power-law noise, a bend improves the log-likelihood by more than 2.2 in only 5\% of light curves, and by more than 4.1 in 1\% (Appendix~\ref{app:diag}). In the sample, 20 and 9 light curves exceed these limits, where about 3.3 and 0.65 are expected. So at least part of the sample has a real bend. The limits come from evenly sampled noise and were not calibrated for each source (Appendix~\ref{app:diag} gives the fractions at the real sampling). Only three light curves are fitted with an index of 2 or steeper, where the calibration problem of Section~\ref{sec:results} applies, and none of them is a candidate.

The Sun passes close to sources near the ecliptic once a year and could produce a false 1-yr period. Nine of our sources lie within $6^\circ$ of the ecliptic, but none has a peak near 1~yr with $p<0.1$. The runs with Gaussian simulations, in flux and in ln flux, give the same picture.

\begin{table*}
\centering
\caption{Blazars with $p<0.01$ under any null in Table~\ref{tab:sample}, repeated with 10\,000 null and 50\,000 calibration simulations per shape (E13, fixed-index flux). NVSS~J141826$-$023336 was selected by its Gaussian ln-flux run (PL-cal, $p=9\times10^{-4}$) and TXS~0059+581 by the first E13 run (PL-fit, $p=7\times10^{-3}$). Columns: type, BLL (BL Lac object) or FSRQ (flat-spectrum radio quasar); period (yr) and trials-corrected p-value under PL-fit and under BPL-avg; p-value under BPL-sup; best PSD, the best-fitting shape. Periods can differ between nulls because the test statistic divides the periodogram by the mean power of each null.}
\label{tab:sample2}
\footnotesize
\adjustbox{max width=\textwidth}{\begin{tabular}{llrrrrrl}
\toprule
Source & Type & Period (PL-fit) & $p$ PL-fit & Period (BPL-avg) & $p$ BPL-avg & $p$ BPL-sup & Best PSD \\
\midrule
PG 1553+113 & BLL & 2.07 & $4.0\times10^{-4}$ & 2.12 & $3.5\times10^{-3}$ & $1.8\times10^{-2}$ & BPL 0.5$\to$2, bend 3 yr \\
PKS 0447$-$439 & BLL & 1.22 & $1.2\times10^{-3}$ & 1.22 & $7.3\times10^{-2}$ & $9.9\times10^{-2}$ & BPL 0.5$\to$2.5, bend 1 yr \\
PKS 0537$-$441 & BLL & 0.74 & $6.8\times10^{-3}$ & 0.74 & $1.5\times10^{-1}$ & $2.5\times10^{-1}$ & BPL 1$\to$3, bend 0.5 yr \\
NVSS J141826$-$023336 & BLL & 2.46 & $2.5\times10^{-2}$ & 2.46 & $3.5\times10^{-1}$ & $4.3\times10^{-1}$ & BPL 0$\to$3, bend 2 yr \\
TXS 0059+581 & FSRQ & 0.88 & $1.5\times10^{-2}$ & 0.88 & $4.8\times10^{-1}$ & $5.3\times10^{-1}$ & BPL 0$\to$2, bend 2 yr \\
\bottomrule
\end{tabular}}
\end{table*}

In the repeat, only PG~1553+113 has a BPL-avg p-value below 0.0455 ($p=3.5\times10^{-3}$, $2.9\sigma$), consistent with the $2.96\sigma$ of Table~\ref{tab:pg} within the simulation error; Section~\ref{sec:pg1553} gives the value after calibrating the full pipeline. The other four reach $p=1.2\times10^{-3}$ to $2.5\times10^{-2}$ under the power-law null but $p>0.05$ under the bending nulls, as Table~\ref{tab:far} predicts for bending noise analyzed with a power-law null. The sample was not selected for periodicity, so these counts are free of the selection that affects the two sources above.

\section{Discussion}\label{sec:discussion}

Our main result is that the significance of a gamma-ray QPO depends strongly on the red-noise model assumed: the same peak can look significant under one model and ordinary under another. That it depends on the model was known \citep[e.g.][]{Vaughan2010,AitBenkhali2020}; we measure how large the effect is. A single power-law null, fitted to the light curve, has a false-alarm rate within about twice nominal for evenly sampled power-law noise (up to about five times with the sampling of our two sources), and fails badly when the PSD bends inside the searched range. The literature does not agree on which case applies to LAT blazars \citep{Ryan2019,Tarnopolski2020,Burd2021,Goyal2022}, and a single 18-yr light curve often cannot tell the two apart. For PG~1553+113 and PKS~0521$-$36 the bend improves the fit by at most 3.5 in log-likelihood, and for PG~1553+113 that improvement probably comes from the peak (Section~\ref{sec:pg1553}).

The blazar sample shows what this means in practice. Under the power-law null, 12 of 65 light curves have a period at $2\sigma$, two to seven times the number expected from its false-alarm rate at the real sampling, and in the repeat with more simulations PKS~0447$-$439 reaches $3.2\sigma$ at 1.22~yr. Under the calibrated bending null the count does not exceed the chance level, and the same period has $p=0.073$. We do not know which of the 12 are false. But a search that uses a fitted power law can report periods that disappear under a bending null, and a few of them will look like detections.

The flux distribution matters as well. Blazar fluxes are closer to lognormal than to Gaussian, and Gaussian null simulations fail for steep noise with a skewed flux distribution even after calibration (Appendix~\ref{app:e13}). In the real light curves, changing from Gaussian to E13 simulations moves the bending nulls by at most $0.19\sigma$ but the power-law nulls by up to $0.73\sigma$ (PG~1553+113, PL-cal: $3.94\sigma$ with Gaussian, $3.21\sigma$ with E13 simulations). The significance under a power-law null therefore depends noticeably on the simulation method, while the calibrated bending result hardly changes.

A bending null is not a full answer either. It can absorb a real signal, as appears to happen for PG~1553+113. Without calibration it is too cautious for most shapes and gives up to twice the nominal rate for steep or long-bend noise. The averaged double bootstrap fixes most of the second problem, but not for steep noise, where the fitted shape and the p-value are correlated, or for power-law noise of index 1 to 1.5 at the real sampling (Section~\ref{sec:pipefar}). There the observed p-value needs one more calibration on noise light curves from the allowed shapes, as done here for PG~1553+113, and only the most cautious allowed shape then keeps the false-alarm rate at or below nominal. The first problem needs a check such as the masked PSD fit, which now has a null distribution.

We suggest that a QPO claim based on LAT data should report:
\begin{enumerate}
\item the significance under both a power-law and a bending null, each calibrated for the fit step and simulated with the flux distribution of the data;
\item the false-alarm rate of the full pipeline at the sampling of the data;
\item the PSD fit with the candidate band excluded, compared with the same fit on pure noise;
\item if the period was published before, a test on later data.
\end{enumerate}

For PG~1553+113 the evidence is suggestive but not a detection. It stays at or below $3\sigma$ under the calibrated bending null, and at 1.8 to 2.4$\sigma$ for the most cautious allowed shape, and the higher values rest on a power-law null chosen after the masked fit (Table~\ref{tab:pgcal}). The 2.18-yr period published in 2015 correlates with the later data at 2.1 to 2.3$\sigma$ (one-sided). The period is also not established once the number of blazars searched is taken into account \citep{Penil2026b,Dinesh2026}; \citet{Yang2026} find $p\approx0.31$ for it after their 41 sources. Searching many blazars makes a chance result more likely. Among 65 light curves without periods, the probability that at least one reaches $p\le3.5\times10^{-3}$, the value of PG~1553+113 in Table~\ref{tab:sample2}, is, for illustration, 20\% if the pipeline has its nominal rate. With the calibrated values of Table~\ref{tab:pgcal} (fixed-index flux) it is 27\% for the weighted value and 73\% for the most cautious shape. These numbers assume 65 independent light curves with the sampling and white-noise share of PG~1553+113, which overstates the pipeline excess for most of the sample. For PKS~0521$-$36 the same steps give no evidence.

Our study has the following limitations.
\begin{enumerate}
\item Simulations. The false-alarm rate of the full pipeline was measured for the sampling of two sources only, with the width of the flux distribution, the white-noise share and the errors fixed at their measured values. We assume a lognormal flux distribution and did not test it here. For steep noise the generator changes the power-law values (Appendix~\ref{app:e13}). These points could change the numbers for single sources, but not the failure of the power-law null on bending noise, which appears with both generators and in every variant.
\item Noise models. Higher-order continuous-time autoregressive moving-average processes \citep{Kelly2014} were not tested. The flux of PG~1553+113 rises after 2019 \citep{Penil2024,Adhikari2024}, and a stationary null treats that rise as red noise. This could change the significance for PG~1553+113 in either direction.
\item Calibration. The weighted second calibration of PG~1553+113 still gives up to four times the nominal false-alarm rate for power-law noise of index 1 to 1.5; the value for the most cautious allowed shape does not. The free-index values change by up to 0.3$\sigma$ with the random numbers of the null bank. Neither point can turn the result into a detection.
\end{enumerate}
In future work, the masked fit could itself be calibrated and used as the null, not only as a check.

\section{Conclusions}

\begin{enumerate}
\item A fitted power-law null gives many false periods when the PSD bends. In non-periodic 18-yr LAT-like light curves it shows a trials-corrected $3\sigma$ period in 27 and 16\% of cases when the PSD bends from slope 0 to 2 at 1 and 3~yr, where 0.27\% is nominal. The least significant power law over all slopes still gives 1.4 to 4.8\% for such bends. It was known that the significance depends on the noise model \citep{Vaughan2010,AitBenkhali2020}; these numbers show how much.
\item A bending null, calibrated by a double parametric bootstrap and averaged over the shapes the data allow, mostly cures this. It stays near nominal for most noise models, but reaches two to three times nominal for index-2 noise, and up to six times for power-law noise of index 1 to 1.5 with the sampling, errors and flux distribution of our two sources. There a second calibration is needed; averaged over the allowed shapes it still gives two to four times nominal, while the most cautious allowed shape keeps the rate at or below nominal. For lognormal fluxes the null simulations should have the same flux distribution: with simulations made with the method of \citet{Emmanoulopoulos2013}, BPL-avg stays within 1.5 times nominal.
\item A fitted bending null can absorb a real periodic signal. Adding a 2.1-yr signal to power-law noise raises the fraction of best fits with a bend at 2 to 3~yr from 10--16 to 26--93\%. A fit with the candidate band excluded helps to reveal this.
\item In 65 LAT blazars the power-law null finds a period at $2\sigma$ in 12, two to seven times the number expected from its false-alarm rate at the real sampling; the calibrated bending null finds 1, where 2.2 to 6.4 are expected. Nine sources exceed the threshold of 4.1 in log-likelihood for a bend, found for ideal power-law noise, where 0.65 are expected.
\item Neither PG~1553+113 nor the non-blazar AGN PKS~0521$-$36 is a detection. After both calibrations, the 2.12-yr period of PG~1553+113 reaches 2.3 to 3.0$\sigma$ (fixed index) and 1.8 to 2.4$\sigma$ (free index) under the bending null. The 2.18-yr period published in 2015 correlates with the later data at 2.1 to 2.3$\sigma$ (one-sided). \citet{Penil2026b}, \citet{Dinesh2026} and \citet{Yang2026} also find that this period is not established after correcting for the number of sources. PKS~0521$-$36 shows no significant period, and the later data neither confirm nor rule out its published periods.
\end{enumerate}
Overall, a QPO claim in a LAT light curve should not rest on a single power-law null; it should be tested against a bending null and, where possible, on later data.

\section*{Data Availability}
Light curves are from the \textit{Fermi}-LAT Light Curve Repository \citep{Abdollahi2023}. The scripts, input light curves and result files needed to reproduce every table and figure are available at \url{https://github.com/Sikandar1992/qpo-red-noise-nulls}.

\appendix
\setcounter{table}{0}
\renewcommand{\thetable}{\thesection\arabic{table}}
\renewcommand{\theHtable}{app.\thesection.\arabic{table}}
\setcounter{figure}{0}
\renewcommand{\thefigure}{\thesection\arabic{figure}}

\section{Code checks}\label{app:validation}
\setcounter{table}{0}

We tested each component of the code separately. The main results are as follows. The mean periodogram of 4000 simulated light curves follows the input PSD to within 6\% for a power law and two bending shapes, consistent with the $3\sigma$ scatter of about 5\% at a single frequency, given the number of frequencies. The vectorized Lomb--Scargle code agrees with \texttt{astropy} to a relative difference of $4\times10^{-13}$, and white noise gives a mean power of 1.00. With the true noise model as the null, the global p-values are uniform (Kolmogorov--Smirnov p = 0.20 and 0.80 for a power law and a bending shape). The Whittle fit recovers a power-law index of 1.00 (scatter 0.11) and a bend at 1~yr (16th to 84th percentile 0.5 to 1~yr). Injected sinusoids of 1.2 and 2.2~yr are recovered at 1.20 and 2.20~yr. The ``Known'' column of Table~\ref{tab:far} is a further check: its false-alarm rates lie between 0.17 and 0.40\%, consistent with 0.27\% given the statistical error of about 0.07\%.

We also tested the E13 generator separately. The flux values follow the input lognormal distribution, the iteration converges for all light curves (median 35 and 55 iterations for $\sigma_{\ln F}=0.5$ and 1.0), and global p-values are uniform when the null uses the same generator. In the searched band, E13 keeps the mean periodogram within 10\% of the input for index-1 and bending shapes at $\sigma_{\ln F}=0.5$ and within about 21\% at 1.0 (PKS~0521$-$36 has 0.60), but it flattens steep spectra. For a power law of index 2 the mean periodogram in the band is 1.02 to 1.50 times the input at $\sigma_{\ln F}=0.5$ and 1.06 to 3.08 times at 1.0, so for steep noise E13 converges without reproducing the requested PSD. For one light curve and a fixed PSD shape, our implementation gives the same p-values as the code of \citet{Connolly2016} within the simulation error.

\section{False alarms with lognormal fluxes}\label{app:e13}
\setcounter{table}{0}

\begin{table*}
\centering
\caption{False-alarm rates (\%) at trials-corrected $3\sigma$ (nominal 0.27\%) for simulated light curves with a lognormal flux distribution, 6000 per row. Rows: true noise model; $\sigma_{\ln F}$, width of the lognormal distribution; null simulations, Gaussian or E13 of the same width. Columns: null procedure (Section~\ref{sec:nulls}). Bold: more than three times nominal. BPL-marg and PL-env were not computed. The Known column is the same in each Gaussian and E13 pair because the same light curves are tested and their null does not depend on the null simulations of the fitted procedures.}
\label{tab:far_e13}
\footnotesize
\adjustbox{max width=\textwidth}{\begin{tabular}{lrlrrrrrrrr}
\toprule
True noise & $\sigma_{\ln F}$ & Null simulations & PL-reg & PL-fit & PL-cal & BPL-fit & BPL-cal & \textbf{BPL-avg} & BPL-sup & Known \\
\midrule
PL 1 & 0.5 & Gaussian & 0.23 & 0.27 & 0.27 & 0.10 & 0.20 & 0.15 & 0.10 & 0.38 \\
PL 2 & 0.5 & Gaussian & 0.07 & \textbf{4.67} & \textbf{15.27} & \textbf{4.43} & \textbf{15.43} & \textbf{4.10} & 0.00 & 0.18 \\
BPL 0$\to$2, bend 1 yr & 0.5 & Gaussian & \textbf{13.05} & \textbf{21.78} & \textbf{18.40} & 0.20 & 0.32 & 0.30 & 0.15 & 0.33 \\
BPL 0$\to$2, bend 3 yr & 0.5 & Gaussian & \textbf{6.30} & \textbf{12.88} & 0.60 & 0.07 & 0.23 & 0.10 & 0.00 & 0.28 \\
PL 1 & 0.5 & E13 & 0.30 & 0.33 & 0.30 & 0.13 & 0.30 & 0.23 & 0.03 & 0.38 \\
PL 2 & 0.5 & E13 & 0.02 & 0.37 & \textbf{0.83} & 0.20 & 0.78 & 0.38 & 0.00 & 0.18 \\
BPL 0$\to$2, bend 1 yr & 0.5 & E13 & \textbf{13.98} & \textbf{24.75} & \textbf{12.17} & 0.28 & 0.38 & 0.38 & 0.10 & 0.33 \\
BPL 0$\to$2, bend 3 yr & 0.5 & E13 & \textbf{6.00} & \textbf{18.42} & \textbf{7.75} & 0.12 & 0.23 & 0.08 & 0.00 & 0.28 \\
\midrule
PL 1 & 1.0 & Gaussian & 0.02 & 0.03 & 0.00 & 0.00 & 0.00 & 0.00 & 0.00 & 0.28 \\
PL 2 & 1.0 & Gaussian & 0.13 & \textbf{1.75} & \textbf{5.55} & \textbf{1.70} & \textbf{5.60} & \textbf{1.80} & 0.00 & 0.20 \\
BPL 0$\to$2, bend 1 yr & 1.0 & Gaussian & \textbf{5.07} & \textbf{10.02} & \textbf{8.60} & 0.13 & 0.18 & 0.18 & 0.08 & 0.30 \\
BPL 0$\to$2, bend 3 yr & 1.0 & Gaussian & \textbf{1.97} & \textbf{4.93} & 0.32 & 0.02 & 0.02 & 0.03 & 0.00 & 0.27 \\
PL 1 & 1.0 & E13 & 0.18 & 0.40 & 0.18 & 0.03 & 0.33 & 0.10 & 0.00 & 0.28 \\
PL 2 & 1.0 & E13 & 0.02 & 0.52 & 0.68 & 0.18 & 0.80 & 0.20 & 0.00 & 0.20 \\
BPL 0$\to$2, bend 1 yr & 1.0 & E13 & \textbf{12.07} & \textbf{32.88} & \textbf{8.85} & 0.28 & 0.35 & 0.32 & 0.15 & 0.30 \\
BPL 0$\to$2, bend 3 yr & 1.0 & E13 & \textbf{5.82} & \textbf{31.33} & \textbf{14.13} & 0.27 & 0.30 & 0.27 & 0.02 & 0.27 \\
\bottomrule
\end{tabular}}
\end{table*}

Table~\ref{tab:far_e13} repeats the false-alarm test of Section~\ref{sec:results} on light curves made with E13, for lognormal flux distributions of width $\sigma_{\ln F}=0.5$ and 1.0. BPL-marg and detection power were not computed for them. With Gaussian null simulations, BPL-avg gives 0.00 to 4.10\%; with E13 null simulations of the same width it gives 0.08 to 0.38\%. On the two bending shapes PL-fit gives 4.9 to 32.9\%. The Gaussian null fails for steep noise with a skewed flux distribution: for a power law of index 2, BPL-avg gives 4.10 and 1.80\% at $\sigma_{\ln F}=0.5$ and 1.0, against 0.38 and 0.20\% when the null is simulated with E13 of the same width. A likely reason is that E13 flattens steep spectra (Appendix~\ref{app:validation}), which Gaussian null simulations do not reproduce. On bending noise the generator changes BPL-avg by at most 0.24 percentage points (0.03 to 0.27\% for the bend at 3~yr and $\sigma_{\ln F}=1.0$), while the power-law null fails with either generator. The null simulations should therefore reproduce the flux distribution of the data, as they do in Section~\ref{sec:data}.

\section{Stability of the false-alarm rates}\label{app:stability}
\setcounter{table}{0}

\begin{table*}
\centering
\caption{Stability of the false-alarm rates (\%, $3\sigma$). Rows: main run and variants (other random seeds, 12-yr baseline, simulations 32 times longer than the light curve, 7-d bins). Columns: PL-fit range over the three strong bends (slope change of about 2, bend at 1 to 3~yr); BPL-avg range over all 12 noise models; number of models for which BPL-avg stays within twice nominal; worst BPL-avg case; range for the known-noise null.}
\label{tab:rob}
\footnotesize
\adjustbox{max width=\textwidth}{\begin{tabular}{lrrrlr}
\toprule
Variant & PL-fit, strong bends & BPL-avg, all & BPL-avg $\le2\times$ nominal & BPL-avg worst case & Known \\
\midrule
Main run (seed 1) & 16.5--27.5 & 0.02--0.50 & 12 of 12 & PL 2 (0.50) & 0.17--0.40 \\
Seed 2 & 20.6--33.5 & 0.02--0.82 & 10 of 12 & PL 2 (0.82) & 0.18--0.37 \\
Seed 3 & 17.6--28.4 & 0.03--0.77 & 10 of 12 & PL 2 (0.77) & 0.08--0.42 \\
12-yr baseline & 8.8--15.0 & 0.05--1.05 & 10 of 12 & BPL 0$\to$2, bend 10 yr (1.05) & 0.13--0.42 \\
Simulations 32$\times$ longer & 24.4--37.0 & 0.07--0.55 & 11 of 12 & PL 2 (0.55) & 0.08--0.35 \\
7-d bins & 50.8--90.3 & 0.10--2.55 & 9 of 12 & BPL 0.3$\to$2.2, bend 1.7 yr (2.55) & 0.12--0.38 \\
\bottomrule
\end{tabular}}
\end{table*}

Table~\ref{tab:rob} gives the details of the stability tests summarized in Section~\ref{sec:results}. PL-env was computed for the main run only. The failure of the power-law null appears in every variant. It is much worse with 7-d bins (51 to 90\%), because the fit is then dominated by high frequencies and says little about the shape near the searched periods. With 28-d bins, BPL-avg stays within twice nominal for 10 to 12 of the 12 noise models in each variant. The worst cases are index-2 power-law noise, which reaches 0.82 and 0.77\% in the two repeat runs, and, for the 12-yr baseline, a bend at 10~yr, close to the length of the light curve (1.05\%). With 7-d bins BPL-avg exceeds twice nominal for three models: index-2 noise (0.70\%), BPL 0.3$\to$2.2, bend 1.7~yr, which is off the grid (2.55\%), and noise with a white-noise floor (1.55\%). Weekly light curves may therefore need a finer grid and an explicit white-noise term, which we did not test. The 7-d run also uses fewer simulations (2000 per shape in the null bank, 4000 for the calibration and 4000 light curves).

\section{Detection rates}\label{app:power}
\setcounter{table}{0}

Table~\ref{tab:power} lists selected detection rates from Fig.~\ref{fig:power}, and those of PL-env.

\begin{table*}
\centering
\caption{Detection rates (\%) at trials-corrected $3\sigma$ with the period recovered within 15\%, 2000 light curves per row. Columns: true noise model; injected period; amplitude in units of the noise rms; detection rate for each null procedure (Section~\ref{sec:nulls}). Values are rounded to whole percent, so 0 and 100 are not exact. For PL-env the period is the one found under the slope that gives the largest p-value. Italic: the null has a false-alarm rate of more than three times nominal on that noise (bold in Table~\ref{tab:far}), so the entry is not usable.}
\label{tab:power}
\footnotesize
\adjustbox{max width=\textwidth}{\begin{tabular}{lrrrrrrrrr}
\toprule
Noise & Period (yr) & Amplitude & PL-fit & PL-env & BPL-fit & BPL-marg & \textbf{BPL-avg} & BPL-sup & Known \\
\midrule
PL 1 & 1.2 & 0.5 & 38 & 34 & 20 & 16 & 36 & 11 & 33 \\
PL 1 & 1.2 & 0.7 & 92 & 90 & 77 & 75 & 87 & 34 & 90 \\
PL 1 & 1.2 & 1.0 & 100 & 100 & 100 & 100 & 100 & 28 & 100 \\
PL 1 & 2.2 & 0.5 & 2 & 1 & 1 & 0 & 4 & 1 & 4 \\
PL 1 & 2.2 & 0.7 & 18 & 13 & 11 & 6 & 28 & 6 & 26 \\
PL 1 & 2.2 & 1.0 & 83 & 78 & 63 & 56 & 83 & 12 & 90 \\
BPL 0$\to$2, bend 1 yr & 1.2 & 0.5 & \textit{51} & \textit{43} & 6 & 6 & 9 & 4 & 8 \\
BPL 0$\to$2, bend 1 yr & 1.2 & 0.7 & \textit{89} & \textit{86} & 35 & 33 & 41 & 20 & 43 \\
BPL 0$\to$2, bend 1 yr & 1.2 & 1.0 & \textit{100} & \textit{100} & 93 & 93 & 95 & 62 & 97 \\
BPL 0$\to$2, bend 1 yr & 2.2 & 0.5 & \textit{4} & \textit{4} & 0 & 0 & 1 & 0 & 2 \\
BPL 0$\to$2, bend 1 yr & 2.2 & 0.7 & \textit{19} & \textit{19} & 3 & 1 & 5 & 0 & 13 \\
BPL 0$\to$2, bend 1 yr & 2.2 & 1.0 & \textit{75} & \textit{76} & 22 & 15 & 34 & 1 & 67 \\
BPL 0$\to$2, bend 3 yr & 1.2 & 0.5 & \textit{71} & \textit{36} & 9 & 5 & 11 & 0 & 11 \\
BPL 0$\to$2, bend 3 yr & 1.2 & 0.7 & \textit{98} & \textit{85} & 49 & 40 & 57 & 8 & 61 \\
BPL 0$\to$2, bend 3 yr & 1.2 & 1.0 & \textit{100} & \textit{100} & 98 & 95 & 98 & 62 & 100 \\
BPL 0$\to$2, bend 3 yr & 2.2 & 0.5 & \textit{11} & \textit{7} & 0 & 0 & 0 & 0 & 0 \\
BPL 0$\to$2, bend 3 yr & 2.2 & 0.7 & \textit{35} & \textit{25} & 1 & 1 & 1 & 0 & 1 \\
BPL 0$\to$2, bend 3 yr & 2.2 & 1.0 & \textit{82} & \textit{75} & 11 & 6 & 14 & 0 & 12 \\
\bottomrule
\end{tabular}}
\end{table*}

\section{Chance passes of a predicted-maximum check}\label{app:tolerance}
\setcounter{table}{0}

Earlier comparisons of predicted and observed peak times use a fixed tolerance. A tolerance of $\pm0.2$ of a period, as used by \citet{Penil2026b}, covers 40\% of each cycle. We applied the check to red-noise light curves without periodicity (power-law index 1 to 2, or a bend at 1~yr; 30-d bins), taking the observed peak as the maximum over the cycle that contains the prediction and the tolerance as $\max(60~{\rm d}, 0.2P_0)$, with $P_0$ the period. Read literally, the rule of \citet{Penil2026b} takes the observed peak as the maximum inside the $\pm0.2P_0$ window itself; every evaluable prediction then passes, which cannot give their 19 of 59, so we used the cycle. A single prediction passes in 28 to 41\% of cases, and three consecutive predictions all pass in 2.5 to 7\%. A pass rate therefore needs a null distribution before it can be read as evidence.

\section{Calibration diagnostics}\label{app:diag}
\setcounter{table}{0}

These runs use the set-up of Section~\ref{sec:setup} (Timmer \& K\"onig noise, 3000 bank and 6000 calibration simulations per shape, 6000 light curves per noise model) unless stated. They are separate runs with their own random seeds, so values that appear also in the main tables can differ from them, for PL-fit and PL-cal on bending noise by more than the binomial error (see below).

\textit{Calibration at the true shape.} Calibrating the plug-in p-value at the true shape instead of the fitted one gives 0.20\% for PL~1, 1.5 and 2 with PL-cal, and 0.32, 0.35 and 0.18\% with BPL-cal (0.27 and 0.17\% for BPL 0$\to$2 with bends at 1 and 3~yr). At $2\sigma$ the PL~2 values are 4.5 and 4.2\%. Calibrated at the fitted shape, the same light curves give 3.3 and 4.1\% at $3\sigma$ (14.5 and 14.6\% at $2\sigma$) for PL~2. For PL~2 noise the fitted index scatters from 1.6 to the grid edge at 3.0 (11\% at the edge), and the rank correlation between fitted index and plug-in p-value is $-0.39$. PL-cal is close to zero for light curves fitted at index 2.0, and gives 2.8, 11 and 18\% for those fitted at 2.5, 2.7 and 3.0. Extending the grid to index 4 raises the rates (PL-fit 2.1\% on PL~1.5, PL-cal 6.9\% on PL~2). A Hann taper or end matching applied to the periodogram used for the fit (data and simulations alike) brings BPL-avg on PL~2 to 0.12 and 0.15\% but raises it to 0.52 and 0.95\% for BPL 0$\to$2, bend 3~yr.

\textit{Depth of the allowed set and family weights.} For PL~2, BPL-avg gives 0.87, 0.73 and 0.73\% for allowed sets within 2, 4 and 8 in log-likelihood, and 0.62\% with equal weight for the power-law and bending families. For BPL 0$\to$2 with bends at 1 and 3~yr it gives 0.30 and 0.08\% (likelihood weights) and 0.33 and 0.00\% (family weights).

\textit{Calibrated threshold for a bend.} Under power-law noise of index 1 to 2, the best bending shape has the higher likelihood in 28 to 48\% of light curves. Its gain $\Delta\ln L$ exceeds 1.4 to 2.2 in 5\% and 2.6 to 4.1 in 1\% of them. We use the upper ends, 2.2 and 4.1, as thresholds in Section~\ref{sec:sample}. With the full pipeline the best bending shape has the higher likelihood in 34 to 66\% of light curves for power laws of index 1 to 2, and the fraction above 2.2 is 3.5 to 6.1\% with the sampling of PG~1553+113 and 2.6 to 11\% with that of PKS~0521$-$36, the largest for index 2. At 11\%, 7 of 65 light curves would exceed 2.2, still well below the 20 found. They are calibrated by simulation because a likelihood-ratio statistic for an extra spectral component does not follow its asymptotic distribution \citep{Protassov2002}.

\textit{30-d bins.} With 222 bins of 30~d the rates agree with the main run within about twice the binomial error (PL~2: BPL-avg 0.68 against 0.50\%, PL-cal 4.4 against 3.8\%, calibrated at the true shape 0.20\%). PL-fit and PL-cal on bending noise are the exception, as the next paragraph explains.

\textit{Scatter between runs.} All light curves in a run are compared with the same simulated null bank and calibration table. A random fluctuation in these tables therefore affects every light curve in the run, and the true scatter between runs is larger than the binomial error. This matters most when the p-values fall in the tail of a few tables. For BPL 0$\to$2, bend 3~yr, over all runs with the 18-yr baseline and 28-d or 30-d bins (Table~\ref{tab:rob} and four further runs), PL-cal ranges from 1.1 to 9.4\% and PL-fit from 16.5 to 24\%, while BPL-avg stays at 0.05 to 0.15\%. The failure of the power-law nulls on bending noise holds in every run; their exact rates do not.

\textit{Masked PSD fit.} Table~\ref{tab:masknull} gives the null distribution of the masked fit of Section~\ref{sec:pg1553}: pure noise with the sampling of PG~1553+113 (222 bins of 30~d), fitted with all frequencies and with the four frequencies inside 1.70 to 2.83~yr removed, for Gaussian and for E13 light curves.

\begin{table*}
\centering
\caption{Masked PSD fit on pure noise, 4000 light curves per row, 222 bins of 30~d, fitted with all frequencies and with the four frequencies inside 1.70 to 2.83~yr excluded. Columns 2--5, Gaussian (Timmer \& K\"onig) light curves: percentage of light curves whose best shape is a power law with the band excluded and with all frequencies; median $\Delta\ln L$ with all frequencies and with the band excluded. $\Delta\ln L$ is the log-likelihood of the best shape of the whole grid minus that of the best power law, so it is 0 when a power law fits best. Columns 6--9, the same for E13 light curves with the flux distribution and white-noise share of PG~1553+113 (fixed-index flux, $\sigma_{\ln F}=0.28$, 15\%), with the fitting bank made the same way.}
\label{tab:masknull}
\footnotesize
\adjustbox{max width=\textwidth}{\begin{tabular}{lrrrrrrrr}
\toprule
 & \multicolumn{4}{c}{Gaussian} & \multicolumn{4}{c}{E13, as PG~1553+113} \\
True noise & PL, band excl. & PL, all & $\Delta\ln L$, all & $\Delta\ln L$, band excl. & PL, band excl. & PL, all & $\Delta\ln L$, all & $\Delta\ln L$, band excl. \\
\midrule
BPL 0$\to$2, bend 2~yr & 0.0 & 0.1 & 4.75 & 4.73 & 0.2 & 0.1 & 4.77 & 4.29 \\
BPL 0$\to$2, bend 3~yr & 0.9 & 0.7 & 3.52 & 3.48 & 1.0 & 0.5 & 4.03 & 3.28 \\
BPL 0.5$\to$2, bend 2~yr & 2.2 & 2.3 & 2.56 & 2.55 & 3.8 & 2.8 & 2.45 & 2.11 \\
BPL 0.5$\to$2, bend 3~yr & 4.3 & 3.7 & 2.05 & 2.05 & 5.2 & 4.1 & 2.12 & 1.72 \\
BPL 0.5$\to$2.5, bend 3~yr & 0.3 & 0.2 & 6.35 & 5.84 & 3.5 & 1.8 & 3.21 & 2.31 \\
BPL 1$\to$2, bend 2~yr & 16.5 & 17.1 & 0.79 & 0.80 & 16.3 & 15.6 & 0.76 & 0.62 \\
BPL 1$\to$2.5, bend 3~yr & 3.7 & 3.2 & 3.98 & 3.73 & 12.2 & 12.0 & 1.05 & 0.81 \\
BPL 0$\to$1.5, bend 10~yr & 15.6 & 15.3 & 0.59 & 0.58 & 13.2 & 11.6 & 0.86 & 0.79 \\
PL 1 & 68.7 & 70.2 & 0.00 & 0.00 & 56.1 & 58.4 & 0.00 & 0.00 \\
PL 1.1 & 62.4 & 63.9 & 0.00 & 0.00 & 49.7 & 52.1 & 0.00 & 0.00 \\
PL 1.5 & 57.7 & 58.6 & 0.00 & 0.00 & 34.2 & 36.4 & 0.14 & 0.15 \\
\bottomrule
\end{tabular}}
\end{table*}

\textit{Power of the PKS~0521$-$36 out-of-sample tests.} For each published period we fitted a sinusoid to the bins before the claim. We added that sinusoid to red noise with the same sampling (a power law of index 0.85 with Timmer \& K\"onig noise, scaled to the residual rms, plus the measured errors; the same Gaussian generator is used for flux and ln flux) and ran the out-of-sample test on each light curve. Table~\ref{tab:pkspower} compares the observed $r$ with the distribution expected if the period were real. The amplitude fitted before the claim is probably an overestimate, since red noise alone gives some amplitude, so the expected $r$ is probably too high.

\begin{table*}
\centering
\caption{PKS~0521$-$36: expected correlation $r$ in the later data if each published period were real (4000 simulations). Columns: amplitude fitted before the claim, in units of the residual rms; observed $r$; median and 16th to 84th percentile of $r$ if the period is real; probability of an $r$ at or below the observed one if the period is real; probability of an $r$ at or above it for noise alone.}
\label{tab:pkspower}
\footnotesize
\adjustbox{max width=\textwidth}{\begin{tabular}{llrrrrr}
\toprule
Claim & Quantity & Amplitude & $r$ & $r$ if real & $P(\le r)$, real & $P(\ge r)$, noise \\
\midrule
1.1~yr \citep{Zhang2021} & flux & 0.03 & 0.19 & 0.00 [-0.16, 0.15] & 0.89 & 0.10 \\
1.1~yr \citep{Zhang2021} & ln flux & 0.23 & 0.13 & 0.14 [-0.03, 0.29] & 0.49 & 0.19 \\
268~d \citep{Sharma2023} & flux & 0.37 & 0.29 & 0.29 [0.11, 0.45] & 0.51 & 0.05 \\
268~d \citep{Sharma2023} & ln flux & 0.34 & 0.21 & 0.27 [0.09, 0.43] & 0.37 & 0.12 \\
295~d \citep{Sharma2023} & flux & 0.26 & 0.17 & 0.19 [-0.01, 0.38] & 0.45 & 0.18 \\
295~d \citep{Sharma2023} & ln flux & 0.17 & 0.15 & 0.10 [-0.10, 0.31] & 0.59 & 0.22 \\
806~d \citep{Sharma2023} & flux & 0.56 & 0.11 & 0.40 [0.13, 0.61] & 0.14 & 0.35 \\
806~d \citep{Sharma2023} & ln flux & 0.55 & 0.39 & 0.40 [0.13, 0.61] & 0.48 & 0.08 \\
\bottomrule
\end{tabular}}
\end{table*}

\textit{Cause of the pipeline excess.} Table~\ref{tab:ablate} repeats the full-pipeline test of Section~\ref{sec:pipefar} with the sampling of PG~1553+113 (fixed-index flux), removing one ingredient at a time (two in the last row). Each row uses its own null bank (20\,000 per shape) and calibration (8000 per shape).

\begin{table*}
\centering
\caption{False-alarm rates (\%, $3\sigma$) of the full pipeline with the sampling of PG~1553+113, with one ingredient changed per row (two in the last row). Compare rows 2 to 5 with row 1, and the last row with rows 4 and 5; 16\,000 noise light curves per entry, binomial error about 0.04 percentage points at nominal. Columns: BPL-avg and PL-cal for each true noise model.}
\label{tab:ablate}
\footnotesize
\adjustbox{max width=\textwidth}{\begin{tabular}{lrrrrrrr}
\toprule
 & \multicolumn{4}{c}{BPL-avg} & \multicolumn{3}{c}{PL-cal} \\
Pipeline variant & PL 1 & PL 1.5 & PL 2 & BPL 0.5$\to$2, bend 3~yr & PL 1 & PL 1.5 & PL 2 \\
\midrule
E13, white noise, per-bin errors (as the pipeline) & 1.71 & 0.75 & 0.35 & 0.21 & 2.21 & 1.06 & 0.44 \\
equal errors in all bins & 1.73 & 0.70 & 0.39 & 0.18 & 2.09 & 0.91 & 0.43 \\
missing bin filled & 1.61 & 0.70 & 0.33 & 0.22 & 1.91 & 0.74 & 0.31 \\
no white noise & 0.18 & 0.71 & 0.47 & 0.12 & 0.24 & 1.43 & 1.02 \\
Timmer \& K\"onig, white noise & 1.91 & 1.11 & 0.43 & 0.19 & 2.51 & 1.54 & 0.68 \\
Timmer \& K\"onig, no white noise & 0.15 & 0.16 & 0.68 & 0.06 & 0.28 & 0.89 & 5.60 \\
\bottomrule
\end{tabular}}
\end{table*}

\textit{Injected signal.} Table~\ref{tab:inject} gives the test of Section~\ref{sec:pg1553}: a 2.12-yr sinusoid with random phase added to power-law noise with the sampling, flux distribution and white-noise share of PG~1553+113 (E13, $\sigma_{\ln F}=0.28$, 15\%), and, for comparison, bending noise without a signal.

\begin{table*}
\centering
\caption{A 2.12-yr signal in power-law noise, and bending noise without a signal; 3000 light curves per row, 222 bins of 30~d, E13 with the flux distribution and white-noise share of PG~1553+113. Columns: true noise; peak amplitude of the injected sinusoid in units of the noise rms; percentage of light curves whose full fit is a bend at 2 or 3~yr; median $\Delta\ln L$ (best shape of the whole grid minus best power law) with all frequencies and with the band 1.70 to 2.83~yr excluded; percentage of light curves whose masked best fit is a power law, for all light curves and for those whose full fit is a bend at 2 or 3~yr; percentage of light curves with the pattern of PG~1553+113 ($\Delta\ln L\ge1$ with all frequencies and $\le0.6$ with the band excluded). The last column is the chance of seeing this pattern under each model, not the chance that the signal of PG~1553+113 is real. Last three rows: added in a later run with the same settings.}
\label{tab:inject}
\footnotesize
\adjustbox{max width=\textwidth}{\begin{tabular}{lrrrrrrr}
\toprule
True noise & Amplitude & Bend at 2--3~yr & $\Delta\ln L$, all & $\Delta\ln L$, band excl. & PL, band excl. & PL, band excl., given bend & PG~1553+113 pattern \\
\midrule
PL 1 & 0.0 & 10.0 & 0.00 & 0.00 & 56.6 & 9.3 & 0.1 \\
PL 1 & 0.5 & 26.4 & 0.44 & 0.00 & 53.1 & 25.6 & 11.8 \\
PL 1 & 0.7 & 44.5 & 1.28 & 0.00 & 51.1 & 33.5 & 34.2 \\
PL 1 & 0.9 & 70.3 & 3.03 & 0.04 & 47.7 & 37.3 & 59.3 \\
PL 1.2 & 0.0 & 13.8 & 0.08 & 0.08 & 42.9 & 10.4 & 0.9 \\
PL 1.2 & 0.5 & 34.6 & 0.87 & 0.15 & 37.6 & 26.5 & 22.7 \\
PL 1.2 & 0.7 & 59.5 & 2.46 & 0.18 & 35.0 & 27.8 & 47.4 \\
PL 1.2 & 0.9 & 83.6 & 5.34 & 0.26 & 30.6 & 27.5 & 63.5 \\
PL 1.5 & 0.0 & 16.2 & 0.16 & 0.16 & 33.4 & 7.0 & 2.1 \\
PL 1.5 & 0.5 & 50.9 & 1.64 & 0.21 & 31.3 & 27.3 & 36.6 \\
PL 1.5 & 0.7 & 76.2 & 4.22 & 0.27 & 26.2 & 25.9 & 60.1 \\
PL 1.5 & 0.9 & 92.7 & 8.22 & 0.32 & 24.2 & 23.3 & 62.3 \\
BPL 0.5$\to$2, bend 3~yr & 0.0 & 42.5 & 2.12 & 1.72 & 5.1 & 1.7 & 5.0 \\
BPL 0$\to$2, bend 2~yr & 0.0 & 46.8 & 4.83 & 4.36 & 0.3 & 0.2 & 1.0 \\
BPL 0$\to$2, bend 3~yr & 0.0 & 55.5 & 3.98 & 3.28 & 0.8 & 0.4 & 2.9 \\
BPL 0.5$\to$2.5, bend 3~yr & 0.0 & 57.4 & 3.08 & 2.25 & 3.2 & 1.5 & 5.6 \\
BPL 0.5$\to$2.5, bend 2~yr & 0.0 & 58.4 & 4.05 & 3.03 & 1.6 & 0.6 & 3.7 \\
BPL 1$\to$2, bend 2~yr & 0.0 & 27.7 & 0.75 & 0.62 & 17.6 & 2.5 & 3.7 \\
BPL 1$\to$2.5, bend 3~yr & 0.0 & 33.8 & 1.10 & 0.84 & 12.4 & 3.0 & 5.3 \\
BPL 0$\to$1.5, bend 10~yr & 0.0 & 26.2 & 0.82 & 0.70 & 14.3 & 3.7 & 3.5 \\
\bottomrule
\end{tabular}}
\end{table*}

\bibliography{apssamp}% Produces the bibliography via BibTeX.

\end{document}